\documentclass[10pt]{article}
\usepackage{jheppub}
\pdfoutput=1
\usepackage{graphicx}
\usepackage{fixltx2e}
\usepackage{slashed}
\usepackage[dvipsnames,table]{xcolor}
\usepackage{hyperref}
\usepackage{xspace}
\usepackage[tight]{subfigure}
\usepackage{amsmath}
\usepackage{caption}
\usepackage{amssymb}
\usepackage{amsfonts}
\usepackage{mathrsfs}
\usepackage{comment}
\usepackage{adjustbox}
\usepackage{afterpage}
\usepackage{verbatim}
\usepackage{booktabs}
\usepackage{array}
\usepackage{multirow}
\usepackage{orcidlink}

\def\citere#1{\mbox{Ref.~\cite{#1}}}

\newcommand{\newc}{\newcommand}
\newc{\beq}{\begin{equation}}
\newc{\eeq}{\end{equation}}
\newc{\bit}{\begin{itemize}}
\newc{\eit}{\end{itemize}}
\newc{\ben}{\begin{enumerate}}
\newc{\een}{\end{enumerate}}
\newc{\bce}{\begin{center}}
\newc{\ece}{\end{center}}
\newc{\bfi}{\begin{figure}}
\newc{\efi}{\end{figure}}

\newcommand{\GeV}{\ensuremath{\,\text{GeV}}\xspace}
\newcommand{\TeV}{\ensuremath{\,\text{TeV}}\xspace}

\newcommand{\Pe}{\ensuremath{\text{e}}\xspace}

\newcommand{\PW}{\ensuremath{\text{W}}\xspace}
\newcommand{\PZ}{\ensuremath{\text{Z}}\xspace}

\newcommand{\GF}{\ensuremath{G_\mu}}

\newcommand{\sw}{s_{\mathrm{w}}}
\newcommand{\cw}{c_{\mathrm{w}}}

\newcommand{\sher}{{\sc Sherpa}\xspace}
\newcommand{\whiz}{{\sc Whizard}\xspace}
\newcommand{\madg}{{\sc MG5\_aMC}\xspace}
\newcommand{\pwhg}{{\sc Powheg-Box}\xspace}

\newcolumntype{.}{D{.}{.}{-1}}
\newcolumntype{d}[1]{D{.}{.}{#1}}
\colorlet{tableoverheadcolor}{gray!37.5}
\colorlet{tableheadcolor}{gray!25}
\colorlet{tablerowcolor}{gray!12.5}

\def\draftdate{\relax}
\def\mda{\relax}
\def\mua{\relax}
\def\mla{\relax}
\def\draft{
\def\thtystars{******************************}
\def\sixtystars{\thtystars\thtystars}
\typeout{}
\typeout{\sixtystars**}
\typeout{* Draft mode!
         For final version remove \protect\draft\space in source file *}
\typeout{\sixtystars**}
\typeout{}
\def\draftdate{\today}
\def\mua{\marginpar[\boldmath\hfil$\uparrow$]%
                   {\boldmath$\uparrow$\hfil}\color{black}%
                    \typeout{marginpar: $\uparrow$}\ignorespaces}
\def\mda{\color{red}\marginpar[\boldmath\hfil$\downarrow$]%
                   {\boldmath$\downarrow$\hfil}%
                    \typeout{marginpar: $\downarrow$}\ignorespaces}
\def\mla{\marginpar[\boldmath\hfil$\rightarrow$]%
                   {\boldmath$\leftarrow $\hfil}%
                    \typeout{marginpar: $\leftrightarrow$}\ignorespaces}
\def\Mua{\marginpar[\boldmath\hfil$\Uparrow$]%
                   {\boldmath$\Uparrow$\hfil}\color{black}%
                    \typeout{marginpar: $\uparrow$}\ignorespaces}
\def\Mda{\color{red}\marginpar[\boldmath\hfil$\Downarrow$]%
                   {\boldmath$\Downarrow$\hfil}%
                    \typeout{marginpar: $\downarrow$}\ignorespaces}
\def\Mla{\marginpar[\boldmath\hfil\textcolor{red}{$\Rightarrow$}]%
                   {\boldmath\textcolor{red}{$\Leftarrow $}\hfil}%
                    \typeout{marginpar: $\leftrightarrow$}\ignorespaces}
\overfullrule 5pt
\oddsidemargin 15mm
\marginparwidth 29mm
}

\begin{document}
\title{Polarization analysis of diboson events at the LHC in the SMEFT framework}

\author[a,1]{Maryam Bayat Makou \note{Corresponding author}\orcidlink{0009-0002-9905-0667},}
\author[a]{Saptaparna Bhattacharya\,\orcidlink{0000-0002-0526-6161},}
\author[b]{Pia Bredt\,\orcidlink{0000-0003-4579-0387},}
\author[c]{Mareen Hoppe\,\orcidlink{0009-0003-0429-2792},}
\author[b]{Wolfgang Kilian\,\orcidlink{0000-0001-5521-5277},}
\author[d,e]{Jakob Linder\,\orcidlink{0009-0008-1212-5392},}
\author[f,g]{Giovanni Pelliccioli\,\orcidlink{0000-0003-3607-3263},}
\author[h]{Rene Poncelet\,\orcidlink{0000-0003-4889-9396},}
\author[f,g]{Emanuele Re\,\orcidlink{0000-0002-9776-9902},}
\author[i]{J\"urgen Reuter\,\orcidlink{0000-0003-1866-0157}}

\affiliation[a]{Southern Methodist University, Department of Physics,  Dallas, TX 75275-0175, USA}
\affiliation[b]{Theoretical Physics 1, Center for Particle Physics Siegen, University of Siegen, Walter-Flex-Str. 3, 57072 Siegen, Germany}
\affiliation[c]{Institute of Nuclear and Particle Physics, TUD Dresden University of Technology, D-01062 Dresden, Germany}
\affiliation[d]{Max-Planck-Institut f\"ur Physik, Boltzmannstrasse 8, 85748 Garching, Germany}
\affiliation[e]{Technische Universit\"at M\"unchen, James-Franck-Strasse 1, 85748 Garching, Germany}
\affiliation[f]{University of Milano--Bicocca, Department of Physics, Piazza della Scienza 3, 20126 Milano, Italy}
\affiliation[g]{INFN, Sezione di Milano--Bicocca, Piazza della Scienza 3, 20126 Milano, Italy}
\affiliation[h]{Institute of Nuclear Physics, ul. Radzikowskiego 152, 31--342 Krakow, Poland}
\affiliation[i]{Deutsches Elektronen-Synchrotron DESY, Notkestr. 85, 22607 Hamburg, Germany}

\emailAdd{mbayatmakou@smu.edu}
\emailAdd{saptaparnab@smu.edu}
\emailAdd{pia.bredt@uni-siegen.de}
\emailAdd{mareen.hoppe@mailbox.tu-dresden.de}
\emailAdd{kilian@physik.uni-siegen.de}
\emailAdd{linder@mpp.mpg.de}
\emailAdd{giovanni.pelliccioli@unimib.it}
\emailAdd{rene.poncelet@ifj.edu.pl}
\emailAdd{emanuele.re@mib.infn.it}
\emailAdd{juergen.reuter@desy.de}

\abstract{We investigate how dimension-six interactions of the Standard Model
Effective Field Theory (SMEFT) modify the four joint polarization
configurations $W_LZ_L$, $W_LZ_T$, $W_TZ_L$, and $W_TZ_T$ in leptonic
$WZ$ production at the LHC. We introduce a measure that separates changes
of the polarization composition from overall rate changes, and we show
that EFT interactions in the production subprocess and in the leptonic
decays have qualitatively different effects. Operators that act in
production, such as those that modify the couplings of the gauge bosons
to quarks or the triple-gauge-boson coupling, change the relative rates
of the polarization configurations, so that operators with the same
effect on the total rate can be distinguished. Modifications of the
couplings of the $Z$ boson to leptons instead rescale all configurations
by a common factor and change only the angular distributions of the
decay leptons. Using classifiers trained on Standard Model samples, we
show that the final-state kinematics retain information on the
polarization configuration, and that the classifiers respond to
operators in production, while no statistically significant score
shifts are observed for the investigated $Z$-decay benchmarks, also
after parton showering and detector simulation.
}
\preprint{COMETA-2026-53, DESY-26-174, LAPTH-063/26, SI-HEP-2026-29}
\maketitle

\section{Introduction}
\label{sec:intro}

The study of electroweak gauge-boson production at the Large Hadron Collider
provides a powerful test of the gauge structure of the Standard Model (SM) and
a sensitive probe of possible effects beyond it~\cite{Green:2016trm,BuarqueFranzosi:2021wrv}.
Diboson processes are particularly important in this context, as they provide
direct access to gauge-boson
self-interactions~\cite{Hagiwara:1986vm,Falkowski:2016cxu} and to the
electroweak symmetry-breaking sector~\cite{Lee:1977eg,Chanowitz:1985hj}.
Among these processes, $WZ$ production offers a clean experimental signature
through its fully leptonic decay
channel~\cite{ATLAS:2016bkj,ATLAS:2019bsc,CMS:2021icx} and provides access to
the polarization states of both massive gauge
bosons~\cite{ATLAS:2019bsc,CMS:2021icx,ATLAS:2022oge}.
The polarization structure of $WZ$ production contains information beyond the
polarization-summed production
rate~\cite{Stirling:2012zt,Baglio:2018rcu,Baglio:2019nmc,Rahaman:2019lab}.
In particular, the longitudinal components are closely connected to
electroweak symmetry
breaking~\cite{Cornwall:1974km,Vayonakis:1976vz,Lee:1977eg,Chanowitz:1985hj},
while the different longitudinal and transverse helicity configurations probe
distinct structures of the underlying scattering
amplitudes~\cite{Baur:1994ia,Azatov:2016sqh,Franceschini:2017xkh,Panico:2017frx}.
The joint polarization of the $WZ$ system can be described through four
configurations, $W_LZ_L$, $W_LZ_T$, $W_TZ_L$, and
$W_TZ_T$~\cite{Ballestrero:2019qoy,BuarqueFranzosi:2019boy,Denner:2020bcz,Denner:2020eck}.
These joint polarization states are experimentally
accessible~\cite{CMS:2020etf,ATLAS:2023zrv,ATLAS:2024qbd,ATLAS:2026kzu}, and
the simultaneous production of longitudinally polarized $W$ and $Z$ bosons has
been observed by the ATLAS Collaboration~\cite{ATLAS:2022oge}.

Possible deviations from the SM can be described in a model-independent way
within the Standard Model Effective Field Theory
(SMEFT)~\cite{Weinberg:1979sa,Buchmuller:1985jz,Grzadkowski:2010es,Brivio:2017vri,Isidori:2023pyp},
in which the SM Lagrangian is supplemented by higher-dimensional operators.
These operators modify the interactions entering $WZ$
production~\cite{Falkowski:2016cxu,Baglio:2017bfe,Grojean:2018dqj,Baglio:2019uty,Baglio:2020oqu,Ellis:2020unq,Ethier:2021bye}
and can therefore affect both the overall production rate and the helicity
structure of the
process~\cite{Azatov:2016sqh,Franceschini:2017xkh,Panico:2017frx,Azatov:2017kzw,Rahaman:2018ujg,Rahaman:2019lab,ElFaham:2024uop}.
Importantly, an EFT-induced enhancement or suppression of the inclusive cross
section does not necessarily imply a corresponding modification of the
polarization composition.
An operator may affect the four polarization channels approximately
uniformly, resulting primarily in an overall rate change, while another
operator may modify the individual polarization channels differently.
In the latter case, resolving the polarization structure provides
complementary information that is obscured when the polarization states are
summed.
Polarized diboson production has been studied within the
SM~\cite{Stirling:2012zt,Ballestrero:2017bxn,Ballestrero:2019qoy,Ballestrero:2020qgv,BuarqueFranzosi:2019boy,Denner:2020bcz,Denner:2020eck,Poncelet:2021jmj,Denner:2021csi,Le:2022lrp,Le:2022ppa,Denner:2022riz,Dao:2023pkl,Denner:2023ehn,Hoppe:2023uux,Javurkova:2024bwa,Denner:2024tlu,Carrivale:2025mjy},
with predictions for $WZ$ production including polarized intermediate gauge
bosons available at NLO QCD~\cite{Denner:2020eck} and NLO
QCD+EW~\cite{Le:2022lrp,Le:2022ppa} accuracy, at NNLO QCD+NLO EW
accuracy~\cite{Pelliccioli:2025com}, and at NLO QCD accuracy matched to parton
showers~\cite{Pelliccioli:2023zpd}.
More recently, these calculations have been extended to the SMEFT, allowing
definite $WZ$ helicity configurations to be studied in the presence of
dimension-6 operators affecting triple-gauge couplings at NLO QCD+PS accuracy~\cite{Haisch:2025jqr}.
The impact of SMEFT interactions on the complete spin-density matrix and spin
correlations of the $WZ$ system has also recently been
investigated using quantum-tomography
techniques~\cite{Aoude:2023hxv,Grossi:2024jae,Pelliccioli:2026ltl,Roberts:2026hxr}.

These developments establish the theoretical framework for studying the
interplay between SMEFT interactions and the polarization structure of $WZ$
production. The question addressed in this work is therefore not simply whether SMEFT
operators modify polarized $WZ$ production, but how different EFT interactions
modify the relative contributions of the four joint polarization
configurations and whether these modifications contain information beyond an
overall change in the production rate.
To address this question, we study the response of $W_LZ_L$, $W_LZ_T$,
$W_TZ_L$, and $W_TZ_T$ to a set of dimension-6 SMEFT operators.
We introduce a polarization-sensitive measure based on the relative EFT-to-SM
response of the four polarization channels, designed to distinguish
approximately uniform rate modifications from genuine changes in the
polarization composition.
This provides a systematic way to identify EFT scenarios for which the
polarization structure carries complementary information.
A central element of the analysis is the distinction between EFT
interactions in the production subprocess and in the leptonic decays of
the gauge bosons. Only the former change the polarization composition;
interactions in the decays rescale the four configurations by a common
factor and, in the $Z$ decay, modify the forward--backward asymmetry of
the decay leptons.
For the operators that act in production, the polarization composition
separates operators that change the total rate in the same way.
We stress that the dimension-6 operators considered in this work cover a much broader set of new-physics effects compared to anomalous triple-gauge couplings considered in previous polarization analyses \cite{ElFaham:2024uop,Haisch:2025jqr}.
Several of these operators are, however, tightly constrained by other
measurements. The operators that modify the couplings of the $Z$ boson to
fermions are restricted by the $Z$-pole precision observables to values
far below the benchmark value used in this work
(Section~\ref{sec:ewpo}), and the operators that enter diboson production
are constrained by global fits to LHC and electroweak
data~\cite{Ellis:2020unq,Ethier:2021bye}. The benchmark points therefore
illustrate the polarization patterns induced by the operators; in general,
they are not scenarios allowed by current data.

A further challenge is that the polarization states of the gauge bosons are
not directly observable on an event-by-event basis.
Instead, polarization information is encoded in the angular and kinematic
correlations of their decay
products~\cite{Collins:1977iv,Mirkes:1992hu,Bern:2011ie,Stirling:2012zt,Aguilar-Saavedra:2015yza,Baglio:2018rcu}.
We therefore also study whether the polarization configurations can be
distinguished in quantities that can be measured, namely the momenta of the charged leptons and the missing
transverse momentum.
Machine-learning techniques are used to combine the information distributed
across the reconstructed event kinematics and to construct
polarization-sensitive
observables~\cite{Searcy:2015apa,Lee:2018xtt,Grossi:2020orx}.
The models are trained exclusively on SM polarized samples and subsequently
applied to EFT samples, allowing us to test whether EFT-induced modifications
of the event topology are reflected in the reconstructed polarization
information.
The study therefore connects three levels of information: the SMEFT
deformation of the underlying interaction, its impact on the joint $WZ$
polarization composition, and its manifestation in experimentally accessible
final-state kinematics.
In this way, we investigate the extent to which polarization provides
complementary information for interpreting possible deviations in $WZ$
production within the SMEFT framework.

\section{Analysis setup}
\label{sec:analysis_setup}

This section summarizes the event generation, SMEFT benchmark setup,
event selection, and kinematic observables. We distinguish the parton-level study from the study with merged 0+1-jet samples after parton showering and detector simulation.
The technical validation of the polarized event-generation setup against
alternative Monte Carlo implementations is presented separately in
Appendix~\ref{app:generator_validation}.

\subsection{Event generation and polarization samples}
\label{sec:event_generation}

We consider polarized $WZ$ production in the fully leptonic decay channel,
\begin{equation}
    pp \rightarrow W^\pm Z
    \rightarrow \ell^\pm\nu\,\ell^+\ell^- .
\end{equation}
Event samples are generated separately for the four joint polarization
configurations,
\begin{equation}
    W_LZ_L,\qquad
    W_LZ_T,\qquad
    W_TZ_L,\qquad
    W_TZ_T,
    \label{eq:polstates}
\end{equation}
using \textsc{MadGraph5\_aMC@NLO}~\cite{Alwall:2014hca,BuarqueFranzosi:2019boy}.\footnote{In
\textsc{MadGraph5\_aMC@NLO} the helicity of a boson in a decay chain is
selected with \texttt{\detokenize{{0}}} (longitudinal) or \texttt{\detokenize{{T}}}
(transverse)~\cite{BuarqueFranzosi:2019boy}. For example, the $W^+_LZ_L$
process with at most one EFT insertion in the production subprocess is
generated with the syntax
\texttt{\detokenize{generate p p > w+{0} z{0} NP<=1, w+ > l+ vl, z > l+ l-}}
and the $W^-$ process is added with \texttt{add process}. The position of
the coupling-order constraint \texttt{NP<=1} determines the subprocess in
which the EFT interaction acts; see Section~\ref{sec:prod_vs_decay}.} This decomposition allows the
longitudinal, transverse\footnote{The transverse polarization state is the coherent sum of the two
transverse helicity states, $\lambda=\pm1$: the interference between them
is retained, whereas the interference between transverse and longitudinal
states is neglected~\cite{BuarqueFranzosi:2019boy}.}, and mixed polarization configurations to be
studied independently in both the SM and SMEFT.

The event samples are generated at leading order (LO) in QCD and at parton level, without parton showering, in the five-flavor scheme. The cross sections of Table~\ref{tab:eftxs} and the distributions of Section~\ref{sec:eft_comparison} are obtained with $10^5$ events for each polarization configuration and EFT benchmark; for the other parton-level results, the samples are regenerated with the same setup and a larger number of events, given in the sections where they are used. Events are stored in Les Houches Event (LHE) format and are used to study the polarization-dependent cross sections, kinematic distributions, and machine-learning reconstruction at parton level.
To investigate the effects of additional QCD radiation and
detector reconstruction, we perform a separate study with merged
0+1-jet samples, which are generated independently of the parton-level
samples, followed by parton showering with
\textsc{Pythia8}~\cite{Bierlich:2022pfr} and detector simulation with
\textsc{Delphes}~\cite{deFavereau:2013fsa}. The matrix elements with
zero and one additional parton are merged with the MLM
scheme~\cite{Alwall:2007fs}, with $\texttt{xqcut}=15\GeV$ at generation
and a matching scale of $22.5\GeV$ in \textsc{Pythia8}, and with the
same choice of scales as the parton-level samples; the strong coupling
of the additional emission is evaluated at its $k_T$ clustering scale.
The showers use \textsc{Pythia} 8.317 with the Monash 2013
tune~\cite{Skands:2014pea}, including multiple parton interactions and
hadronization, and the detector simulation uses \textsc{Delphes} 3.5.1
with the standard ATLAS card, without pileup. As in the parton-level
samples, the boson helicities are defined in the partonic
center-of-mass frame. In events with an additional jet this frame
differs from the $WZ$ rest frame, because the $WZ$ system recoils
against the jet. Polarization classification is performed at both levels, with level-specific feature sets; the comparison tests feasibility but does not isolate shower or detector effects. The two studies are presented in Sections~\ref{sec:ml}
and~\ref{sec:shower_stability}, respectively.

The merged samples are also generated at LO in QCD. The parton-level samples contain
no QCD radiation, so that the $WZ$ system has no transverse momentum at
matrix-element level. The merged 0+1-jet samples are also LO accurate:
they describe the leading real emission and the recoil of the $WZ$
system, but not the virtual corrections. NLO QCD corrections are large
for this process. In the inclusive setup of
Appendix~\ref{sec:smeft_nlo} they increase the SM cross section by a
factor of 1.68, and they are not described by a common $K$-factor for
the SMEFT contributions. In the SM, polarized $WZ$ predictions at NLO
QCD and beyond are
available~\cite{Denner:2020eck,Le:2022lrp,Pelliccioli:2025com,Pelliccioli:2023zpd}.
In the SMEFT, polarized predictions at NLO QCD matched to parton showers
exist only for the bosonic operators that induce anomalous triple-gauge
couplings~\cite{Haisch:2025jqr}. For the operators that modify the
couplings of the gauge bosons to fermions, which give the largest
effects in this study, polarized NLO QCD predictions are beyond the
current state of the art. A consistent NLO QCD study of the operators of
Table~\ref{tab:dim6} is therefore not yet possible, and all results of
this paper are obtained at LO. They illustrate the polarization patterns
induced by the operators; they are not precision predictions of the
polarized rates.

The polarized event-generation setup has been validated
against alternative Monte Carlo implementations in both
the SM and SMEFT, with overall good agreement within
the accuracy of the different approximations employed.
Details of this comparison and of the different
approximations employed by the generators are given
in Appendix~\ref{app:sec_validation}.

\subsection{SMEFT setup}
\label{sec:smeft_setup}

We study the set of dimension-6 SMEFT operators listed in
Table~\ref{tab:dim6}. The selected operators modify interactions relevant to $WZ$ production, including gauge-boson self-interactions and gauge-boson--fermion interactions.
The set contains the operators that modify the $WZ$ production
subprocess at tree level, $c_W$, $c_{\widetilde W}$, $c_{HWB}$,
$c_{HDD}$, $c_{Hq3}$ and $c_{Hq1}$, and the operators that enter through
the input parameters or the couplings of the $W$ and $Z$ bosons to
leptons, $c_{Hl3}$, $c_{ll1}$, $c_{Hl1}$ and $c_{He}$. It also contains four operators that
do not contribute to this process at tree level: $c_{HW}$ and
$c_{H\Box}$, which require a Higgs boson, and $c_{Hu}$ and $c_{Hd}$,
which modify only the couplings of the $Z$ boson to right-handed quarks
(Section~\ref{sec:prod_vs_decay}). Their samples are SM samples in
effect and serve as a control of the SM reference
(Section~\ref{sec:eft_comparison}).
In order to isolate their individual effects on the polarization structure, each Wilson coefficient is switched on separately while all remaining
coefficients are set to zero. Unless stated otherwise, the benchmark
value
\begin{equation}
    {c_i}/{\Lambda^2}=1~\mathrm{TeV}^{-2}
\end{equation}
is used throughout the analysis.
For each EFT benchmark, samples are generated separately for the four
joint polarization configurations, enabling a direct comparison of the EFT response of each polarization channel with the corresponding SM prediction.

In the polarized decay-chain setup, the EFT interaction can be restricted
to the $WZ$ production subprocess or to either leptonic decay. The
benchmark samples used for the distributions of
Section~\ref{sec:eft_comparison} and the polarization-shape metric of
Section~\ref{sec:ranking} have the EFT insertion in the $Z\to\ell\ell$
decay, while the ML-score studies of Sections~\ref{sec:eft_ml}
and~\ref{sec:shower_stability} use benchmarks with the insertion in the
production and in the $Z$ decay. We therefore distinguish their effects on the decay distributions from the
production-level
polarization changes studied in Section~\ref{sec:prod_vs_decay}.

\begin{table}[htbp]
\centering
\begin{tabular}{lll}
\hline
Type & Operator & Wilson coefficient \\
\hline\\[-0.3cm]

\multirow{6}{3.9cm}{
Gauge-boson\\ self-interactions
} & $\epsilon_{IJK} W^{I\nu}_{\mu} W^{J\rho}_{\nu}
W^{K\mu}_{\rho}$
& $c_W$ \\[0.1cm]

& $\epsilon_{IJK} \widetilde{W}^{I\nu}_{\mu}
W^{J\rho}_{\nu}W^{K\mu}_{\rho}$
& $c_{\widetilde W}$ \\[0.1cm]

& $H^\dagger H W^I_{\mu\nu}W^{I\mu\nu}$
& $c_{HW}$ \\[0.1cm]

& $H^\dagger\tau^I H W^I_{\mu\nu}B^{\mu\nu}$
& $c_{HWB}$ \\[0.1cm]

& $(H^\dagger H)\Box(H^\dagger H)$
& $c_{H\Box}$ \\[0.1cm]

& $(H^\dagger D_\mu H)^*(H^\dagger D^\mu H)$
& $c_{HDD}$ \\[0.1cm]
\hline\\[-0.3cm]

\multirow{7}{3.9cm}{
Gauge-boson--fermion\\ interactions
}&$(H^\dagger i\overleftrightarrow{D}{}_\mu^I H)
(\bar q_p\tau^I\gamma^\mu q_r)$
& $c_{Hq3}$ \\[0.1cm]

&$(H^\dagger i\overleftrightarrow{D}_\mu H)
(\bar q_p\gamma^\mu q_r)$
& $c_{Hq1}$ \\[0.1cm]

&$(H^\dagger i\overleftrightarrow{D}_\mu H)
(\bar u_p\gamma^\mu u_r)$
& $c_{Hu}$ \\[0.1cm]

&$(H^\dagger i\overleftrightarrow{D}_\mu H)
(\bar d_p\gamma^\mu d_r)$
& $c_{Hd}$ \\[0.1cm]

&$(H^\dagger i\overleftrightarrow{D}{}_\mu^I H)
(\bar l_p\tau^I\gamma^\mu l_r)$
& $c_{Hl3}$ \\[0.1cm]

&$(H^\dagger i\overleftrightarrow{D}_\mu H)
(\bar l_p\gamma^\mu l_r)$
& $c_{Hl1}$ \\[0.1cm]

&$(H^\dagger i\overleftrightarrow{D}_\mu H)
(\bar e_p\gamma^\mu e_r)$
& $c_{He}$ \\[0.1cm]
\hline\\[-0.3cm]
\multirow{2}{3.9cm}{
Four-fermion \\interactions}
& \multirow{2}{5cm}{$(\bar l_p\gamma_\mu l_r)(\bar l_s\gamma^\mu l_t)$}
& \multirow{2}{5cm}{$c_{ll1}$} \\
& & \\[0.1cm]
\hline
\end{tabular}
\caption{Dimension-6 SMEFT operators considered in this study.}
\label{tab:dim6}
\end{table}

In the $\{\GF, M_Z, M_W\}$ input scheme of the event samples, with
flavor-universal Wilson coefficients and massless fermions, ten of
the operators of Table~\ref{tab:dim6} modify the couplings of the $Z$
boson to fermions at tree level. Writing $\epsilon=v^2/\Lambda^2$ and $c_i\equiv C_i$ for the dimensionless
Wilson coefficients, the couplings of the $Z$ boson to left- and
right-handed fermions are
\begin{equation}
g^f_{L,R}
=
(1+\eta)\left(T^3_f-Q_f\,\sw^2\right)
-Q_f\,\delta s^2
+\Delta g^f_{L,R},
\label{eq:zcouplings}
\end{equation}
where $\sw^2=1-M_W^2/M_Z^2$, and $\sw$ and $\cw$ denote the sine and
cosine of the weak mixing angle. The universal shifts are
\begin{equation}
\eta=-\epsilon\left(c_{Hl3}-\frac{c_{ll1}}{2}+\frac{c_{HDD}}{4}\right),
\qquad
\delta s^2=-\epsilon\left(\frac{\cw^2}{2}\,c_{HDD}+\sw\cw\,c_{HWB}\right),
\label{eq:universal_shifts}
\end{equation}
and the operators with fermion currents contribute
\begin{align}
\Delta g^{\nu}_{L}&=-\frac{\epsilon}{2}\left(c_{Hl1}-c_{Hl3}\right),
&
\Delta g^{\ell}_{L}&=-\frac{\epsilon}{2}\left(c_{Hl1}+c_{Hl3}\right),
&
\Delta g^{\ell}_{R}&=-\frac{\epsilon}{2}\,c_{He},
\nonumber\\
\Delta g^{u}_{L}&=-\frac{\epsilon}{2}\left(c_{Hq1}-c_{Hq3}\right),
&
\Delta g^{d}_{L}&=-\frac{\epsilon}{2}\left(c_{Hq1}+c_{Hq3}\right),
&
\Delta g^{u}_{R}&=-\frac{\epsilon}{2}\,c_{Hu},
\nonumber\\
\Delta g^{d}_{R}&=-\frac{\epsilon}{2}\,c_{Hd}.
\label{eq:direct_shifts}
\end{align}
The couplings are linear in the Wilson coefficients, which corresponds
to one EFT insertion per amplitude, as in the event samples.
These couplings determine the effects of the operators on the
$Z\to\ell\ell$ decay discussed in Section~\ref{sec:prod_vs_decay} and the
$Z$-pole constraints of Section~\ref{sec:ewpo}.

The operators $c_{Hl1}$ and $c_{He}$ modify only the couplings of the
$Z$ boson to leptons and therefore act in this process only in the
$Z\to\ell\ell$ decay; at $C_i/\Lambda^2=1\TeV^{-2}$ they change the
$Z\to\ell\ell$ rate by $+14\%$ and $-10\%$ and the lepton asymmetry
$A_\ell$ of Eq.~\eqref{eq:zdecay_angle} by $+45\%$ and $+63\%$,
respectively.

\subsection{Event selection and kinematic observables}
\label{sec:observables}
For the construction of the kinematic observables, we consider the
representative decay channel
\begin{equation}
\label{eq:processdef}
pp\rightarrow
W^+(\rightarrow e^+\nu_e)
Z(\rightarrow\mu^+\mu^-)+X.
\end{equation}

The input parameters and event-selection requirements follow
Refs.~\cite{Pelliccioli:2025com,ATLAS:2022oge}.

The event samples are generated for proton--proton collisions at
$\sqrt{s}=13$ TeV using the NNPDF3.1 NNLO PDF set with
$\alpha_s(M_Z)=0.118$ and LUXqed photon contributions \cite{Manohar:2016nzj}
(LHAPDF ID 325100). The renormalization and factorization
scales are set event by event to the default dynamical scale of
\textsc{MadGraph5\_aMC@NLO} 2.9.24
(\texttt{\detokenize{dynamical_scale_choice = -1}}), the transverse mass
of the $2\to2$ system obtained by a $k_T$ clustering of the final state.

We use SMEFTsim 3.0~\cite{Brivio:2017btx,Brivio:2020onw} with $U(3)^5$ flavor symmetry and
the $\{M_W,M_Z,G_F\}$ input scheme, with
$M_W=80.387$ GeV, $M_Z=91.1876$ GeV and
$G_F=1.166379\times10^{-5}$ GeV$^{-2}$.
The $W$- and $Z$-boson widths are fixed to
$\Gamma_W=2.085$ GeV and $\Gamma_Z=2.4952$ GeV,
respectively, without EFT corrections to the widths.

At generation level, the only explicit kinematic cut is
$66 < m_{\ell\ell} < 116$ GeV for the lepton pair from
the $Z$-boson decay, with a Breit--Wigner cutoff parameter
of 15 restricting the resonant bosons to the vicinity of
their mass shells. No additional cuts on lepton transverse
momenta, pseudorapidities, angular separations or missing
transverse momentum are imposed.

At analysis level, the only applied selection requires
exactly three leptons, without further kinematic cuts.

The observables comprise the invariant masses and transverse momenta of
the leptons, of lepton pairs and of the system of the four leptons
including the neutrino; the rapidities of the leptons and the rapidity,
azimuthal and angular separations between them; the polar decay angles
$\cos\theta^*$ of the positively charged leptons; and the scattering
angle $|\cos\theta_W|$ of the $W$ boson in the $WZ$ center-of-mass
frame~\cite{ATLAS:2024qbd}. The complete list and the definition of
$|\cos\theta_W|$ are given in Appendix~\ref{app:observables}.

Observables that depend on the neutrino momentum are evaluated in two
versions. The first uses the MC-truth neutrino momentum. The second
emulates the experimental situation: only the transverse momentum of the
neutrino is taken from the MC truth, as a proxy for the missing
transverse momentum, and the longitudinal momentum is obtained from the
on-shell condition $(p_{e^+}+p_{\nu_e})^2=M_W^2$. Of the two solutions,
the one with the smaller $|p_{z,\nu_e}|$ is chosen, as in
Ref.~\cite{ATLAS:2019bsc}.

The observables defined in this section provide the common input for the
polarization-resolved SM--EFT comparison in the following section and
for the machine-learning study in Section~\ref{sec:ml}.

\section{SMEFT effects on polarized $WZ$ production}
\label{sec:eft_pol}

Using the event samples and observables defined above, we investigate
how the considered dimension-6 SMEFT interactions modify polarized
$WZ$ production. The central question is whether an EFT interaction affects the four
polarization channels approximately uniformly, corresponding primarily
to a change in the overall production rate, or whether it changes their relative contributions and therefore modifies the polarization
composition of the $WZ$ system. We first discuss where in the process
the EFT interaction acts (Section~\ref{sec:prod_vs_decay}), since this
determines whether it can change the polarization composition at all.
We then analyze the benchmark samples used in the remainder of the paper
(Sections~\ref{sec:eft_comparison}--\ref{sec:ranking}).

\subsection{Production versus decay insertion of the EFT vertex}
\label{sec:prod_vs_decay}

In the narrow-width decay-chain approach, the production of the $W$ and
$Z$ bosons and their leptonic decays are separate subprocesses, and a
dimension-6 interaction can be inserted at each of the three vertices
independently. In \textsc{MadGraph5\_aMC@NLO} the placement follows from
the position of the coupling-order constraint in the process
definition: a constraint written before the first decay applies to the
production subprocess, whereas a constraint attached to a decay applies
to that decay only. For the $W^+_LZ_L$ configuration, the three
placements correspond to the process definitions
\begin{small}
\begin{verbatim}
generate p p > w+{0} z{0} NP<=1, w+ > l+ vl, z > l+ l-    (production)
generate p p > w+{0} z{0}, w+ > l+ vl NP<=1, z > l+ l-    (W decay)
generate p p > w+{0} z{0}, w+ > l+ vl, z > l+ l- NP<=1    (Z decay)
\end{verbatim}
\end{small}
\noindent where \texttt{NP<=1} allows at most one EFT insertion in the
corresponding subprocess, and the subprocesses without this constraint
are generated in the SM. The benchmark samples of
Sections~\ref{sec:eft_comparison}--\ref{sec:ranking} correspond to the
third definition; the machine-learning study of
Section~\ref{sec:eft_ml} uses samples of the first and of the third
definition.
The three placements probe different physics, and
only an insertion in the production subprocess changes the relative
rates of the four polarization configurations.

\begin{figure}[htbp]
\centering
\includegraphics[width=0.95\textwidth]
{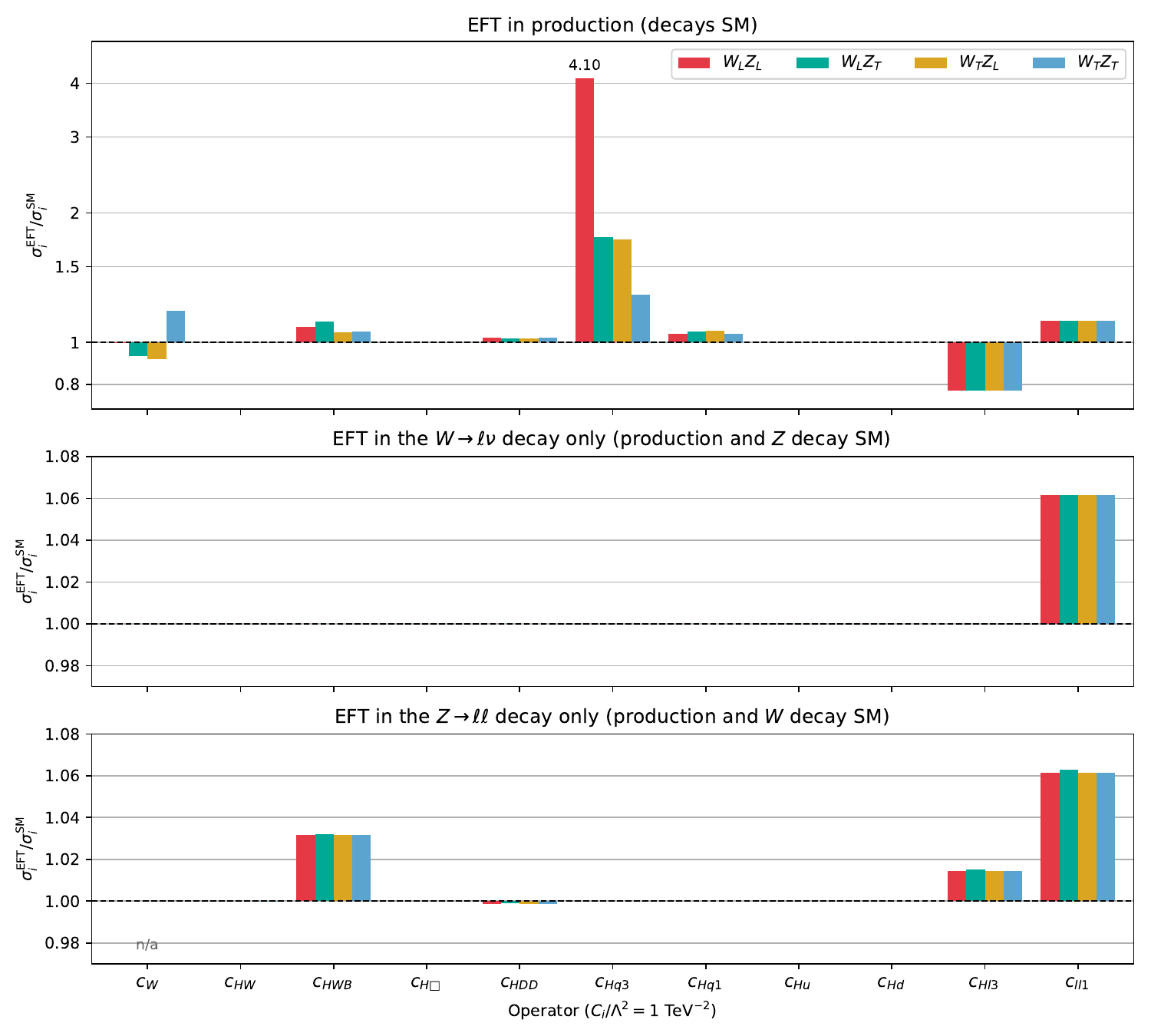}
\caption{
Ratios $R_i=\sigma_i^{\mathrm{EFT}}/\sigma_i^{\mathrm{SM}}$ of the four
polarization configurations for $C_i/\Lambda^2=1\TeV^{-2}$, with the EFT
interaction inserted in the production subprocess (top, logarithmic
scale), in the $W\to\ell\nu$ decay (middle), or in the $Z\to\ell\ell$
decay (bottom). In each case the rest of the process is kept at its SM
value. A missing bar corresponds to $R_i=1$. The production ratios of
$c_W$, $c_{HWB}$, $c_{HDD}$, $c_{Hq3}$ and $c_{Hq1}$ come from samples
with up to $10^6$ events per configuration, with statistical
uncertainties below 0.1\%; those of $c_{Hl3}$ and $c_{ll1}$ are the
analytic factors given in the text. The $Z$-decay ratios are taken from
Table~\ref{tab:eftxs}, which does not contain $c_W$.
}
\label{fig:prod_vs_decay}
\end{figure}

To separate the three contributions, we compare samples in which the
EFT interaction is restricted to production, to the $W\to\ell\nu$
decay, or to the $Z\to\ell\ell$ decay, with the remaining parts of the
process kept at their SM values. For each benchmark and each
polarization configuration $i$ we consider the ratio
\begin{equation}
R_i =
\frac{\sigma_i^{\mathrm{EFT}}}
     {\sigma_i^{\mathrm{SM}}},
\qquad
i =
\left(
W_LZ_L,\,
W_LZ_T,\,
W_TZ_L,\,
W_TZ_T
\right),
\label{eq:ratio}
\end{equation}
where $\sigma_i^{\mathrm{EFT}}$ and $\sigma_i^{\mathrm{SM}}$ are the
integrated cross sections of configuration $i$ with and without the EFT
interaction. The ratios are thus total rate changes; they are not
computed bin by bin. For the insertion in production, we use samples
generated directly at each point with the settings of
Section~\ref{sec:ranking}, at $C_i/\Lambda^2=-1$ and $1\TeV^{-2}$ and,
for $c_W$ and $c_{Hq3}$, also at $2\TeV^{-2}$. Each sample has $10^6$
events per configuration, except six with between $7.5\times10^5$ and
$10^6$ events, and the statistical uncertainties of the resulting ratios
are below 0.1\%. The $W$-decay ratios are obtained by reweighting
polarized $pp\to W^\pm Z\to 3\ell\nu$ samples at $\sqrt{s}=13.6\TeV$; an
insertion in the $W$ decay rescales the four configurations by a common
factor that does not depend on the collision energy. For the
$Z$-decay insertion we use the cross sections of
Table~\ref{tab:eftxs} in Section~\ref{sec:eft_comparison}, divided by the common entries of the six
operators that do not act at the $Z\to\ell\ell$ vertex ($c_{H\Box}$,
$c_{Hq3}$, $c_{Hq1}$, $c_{Hu}$, $c_{Hd}$ and $c_{\widetilde W}$), which
are the SM cross sections of these samples. The resulting
ratios are shown in Figure~\ref{fig:prod_vs_decay}.

\paragraph{Production.}
When the operators act in the production subprocess, the four
polarization configurations respond very differently. The largest
effect is induced by $c_{Hq3}$, which modifies the $W$--quark coupling
and generates a $q\bar q'VV$ contact interaction. Its contribution to
the longitudinal amplitudes grows with the partonic center-of-mass
energy, as expected from the Goldstone-boson equivalence
theorem~\cite{Franceschini:2017xkh,Panico:2017frx}. At the benchmark
point the $W_LZ_L$ cross section increases by a factor of $4.10$,
compared with factors of $1.76$, $1.73$ and $1.29$ for $W_LZ_T$,
$W_TZ_L$ and $W_TZ_T$. The triple-gauge operator $c_W$ shows the
opposite pattern. It leaves the $W_LZ_L$ rate unchanged within the
statistical precision of 0.05\%, increases the $W_TZ_T$ rate by 18.5\%,
and reduces the two mixed configurations by 7--9\%. This follows from the helicity structure
of the anomalous coupling generated by
$c_W$~\cite{Hagiwara:1986vm}, which does not contribute to the
amplitude with two longitudinal bosons. The operators $c_{HWB}$ and
$c_{Hq1}$ give smaller effects that differ between the configurations,
of up to 12\% and 7\%, respectively, and $c_{HDD}$ changes the four
rates by 2.3--2.6\%.

The operators $c_{Hl3}$ and $c_{ll1}$ rescale all four configurations by
the same factor. In the production subprocess they enter only through
the shift of the input parameter $\GF$, which is extracted from muon
decay. This gives $(1-2\epsilon)^2=0.772$ for $c_{Hl3}$ and
$(1+\epsilon)^2=1.125$ for $c_{ll1}$, with $\epsilon=v^2/\Lambda^2=0.0606$.
The remaining operators do not contribute at tree level. $c_{HW}$ and
$c_{H\Box}$ require a Higgs boson in the process. In the limit of
massless quarks, $c_{Hu}$ and $c_{Hd}$ modify only the couplings of the
$Z$ boson to right-handed quarks, which cannot appear on a quark line
that also couples to the $W$ boson.

\begin{figure}[htbp]
\centering
\includegraphics[width=0.95\textwidth]
{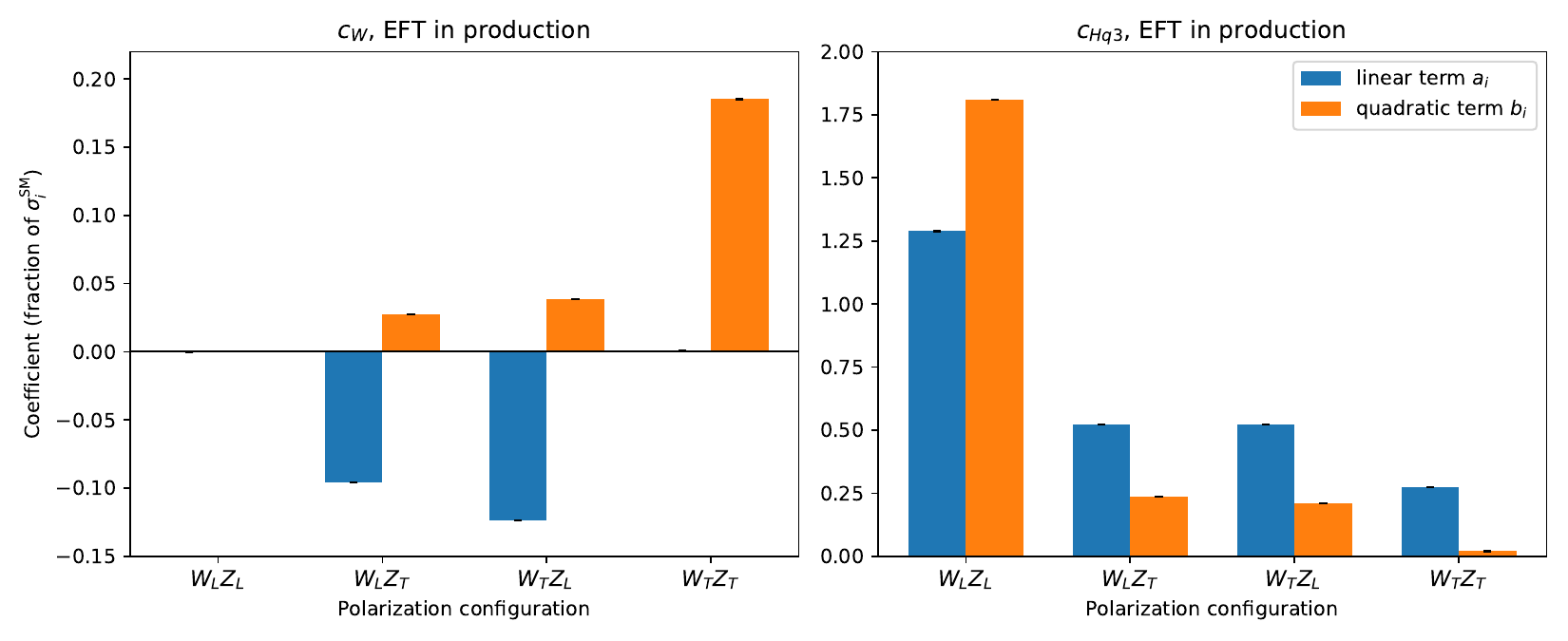}
\caption{
Linear ($a_i$) and quadratic ($b_i$) coefficients of
Eq.~\eqref{eq:lin_quad} for $c_W$ (left) and $c_{Hq3}$ (right), with the
EFT interaction inserted in the production subprocess, from a fit to
samples at $C_i/\Lambda^2=-1$, 0, 1 and $2\TeV^{-2}$ with up to $10^6$
events per configuration. The error bars show the statistical
uncertainties, which are below 0.001. The two panels use different
vertical scales.
}
\label{fig:lin_quad}
\end{figure}

\paragraph{Linear and quadratic terms.}
The benchmark samples contain the SM, the interference and the squared
EFT contribution. Writing
\begin{equation}
R_i(c) = 1 + a_i\,c + b_i\,c^2,
\label{eq:lin_quad}
\end{equation}
we extract the linear and quadratic coefficients $a_i$ and $b_i$ from
a fit to the cross sections at $c=-1$, 0, 1 and $2\TeV^{-2}$. The fit
has one degree of freedom, and its $\chi^2$ is below 4 in all eight
cases, so the samples follow Eq.~\eqref{eq:lin_quad} within their
statistical uncertainties. The
coefficients are shown in Figure~\ref{fig:lin_quad} for $c_W$ and
$c_{Hq3}$.

For $c_W$, the interference with the SM is confined to the mixed
configurations, $a_{W_LZ_T}=-0.096$ and $a_{W_TZ_L}=-0.124$. In the
$W_TZ_T$ configuration the linear term almost vanishes,
$a_{W_TZ_T}=0.001$, while the quadratic term is the largest of the four,
$b_{W_TZ_T}=0.185$. This is the known non-interference of the
triple-gauge operator with the SM transverse amplitudes in $2\to2$
scattering~\cite{Azatov:2016sqh}. At linear order in $1/\Lambda^2$, the
sensitivity of the polarization-resolved rates to $c_W$ therefore comes
almost entirely from the mixed configurations, unless the interference
is recovered through angular observables~\cite{Azatov:2017kzw}. For
$c_{Hq3}$, both coefficients decrease from $W_LZ_L$ to $W_TZ_T$. In the
$W_LZ_L$ configuration the quadratic term exceeds the linear one,
$b_{W_LZ_L}=1.81$ against $a_{W_LZ_L}=1.29$, so a linear truncation of
the EFT expansion is not reliable there at the benchmark value. Because
$W_TZ_T$ accounts for about 76\% of the SM rate, it nevertheless carries
the largest absolute interference contribution.

\paragraph{$W$ decay.}
With the EFT interaction inserted in the $W\to\ell\nu$ decay, only
$c_{ll1}$ has an effect. It rescales all four configurations by the
same factor, $(1+\epsilon/2)^2=1.0615$, and every other operator gives
$R_i=1$ exactly. The cancellation for $c_{Hl3}$ follows from the
extraction of $\GF$ in muon decay, which proceeds through the same
$W$--lepton vertex: the operator shifts the vertex and the extracted
$\GF$ by compensating amounts. The four-lepton operator $c_{ll1}$ enters
muon decay only as a contact interaction and therefore survives as a
normalization. In the $m_W$ input scheme, $c_{HDD}$ and $c_{HWB}$ do not
modify the $W$ coupling. Since the factor is the same for every event,
an EFT insertion in the $W$ decay changes neither the polarization
composition nor any kinematic distribution.

\paragraph{$Z$ decay.}
With the EFT interaction inserted in the $Z\to\ell\ell$ decay, $c_{HWB}$,
$c_{HDD}$ and $c_{Hl3}$ modify the couplings $g_L$ and $g_R$ of the $Z$
boson to left- and right-handed leptons, Eq.~\eqref{eq:zcouplings}, and $c_{ll1}$ again acts
through $\GF$. The corresponding ratios obtained from
Table~\ref{tab:eftxs} are $1.032$, $0.999$, $1.015$ and $1.062$,
respectively. They are the same for the four
configurations to within 0.1\% and agree with the tree-level
expectation in the $m_W$ input scheme. The rate change is uniform
because it is integrated over the decay angles. The angular
distribution of the $Z$ decay, however, depends on the lepton asymmetry
$A_\ell$,
\begin{equation}
\frac{1}{\Gamma}\frac{d\Gamma}{d\cos\theta^*}
=
\frac{3}{8}\left(1+\cos^2\theta^*\right)\left(f_L+f_R\right)
\pm
\frac{3}{4}A_\ell\cos\theta^*\left(f_L-f_R\right)
+
\frac{3}{4}\sin^2\theta^*\,f_0,
\qquad
A_\ell=\frac{g_L^2-g_R^2}{g_L^2+g_R^2},
\label{eq:zdecay_angle}
\end{equation}
where $f_{L,R,0}$ are the helicity fractions of the $Z$ boson, and the
upper (lower) sign applies when $\theta^*$ is the angle of the negatively
(positively) charged lepton in the $Z$ rest frame. A longitudinal $Z$
boson decays as $\sin^2\theta^*$ independently of the couplings, so the
$W_LZ_L$ and $W_TZ_L$ configurations are affected only through their
rates. For a transverse $Z$ boson, the forward--backward term is
proportional to $A_\ell$. At $C_i/\Lambda^2=1\TeV^{-2}$, $c_{HWB}$,
$c_{HDD}$ and $c_{Hl3}$ change $A_\ell$ by about $0.19$, $0.18$ and
$0.10$, respectively, from its tree-level value of $0.215$ in the $m_W$
input scheme, while $c_{ll1}$ leaves it unchanged. The term proportional to $A_\ell$ is odd under the exchange of the two
leptons, $\theta^*\to\pi-\theta^*$. More generally, for massless
leptons the amplitude with a right-handed $\ell^-$ equals the amplitude
with a left-handed $\ell^-$ with the two lepton momenta exchanged and
$g_L$ replaced by $g_R$. After any selection that treats the $\ell^-$
and the $\ell^+$ alike, the rate of each configuration therefore depends
on the couplings only through $g_L^2+g_R^2$, and the four
configurations are rescaled by the same factor as without a selection
(Section~\ref{sec:ranking}). Only observables that distinguish the two
charges, such as the $\cos\theta^*$ distribution of the $\ell^-$, are
sensitive to $A_\ell$ (Figure~\ref{fig:sensitivity}). The size of these shifts should be compared with the Z-pole
measurement $A_\ell=0.1513\pm0.0021$~\cite{ALEPH:2005ab}: at the
benchmark value they exceed the experimental uncertainty by a factor of
50--100. The resulting constraints on the Wilson coefficients are
derived in Section~\ref{sec:ewpo}.

\paragraph{Implications for the benchmark samples.}
Only the insertion in the production subprocess modifies the
polarization composition of the $WZ$ system itself. The benchmark
samples of Sections~\ref{sec:eft_comparison}--\ref{sec:ranking}, and
the decay-insertion samples of Section~\ref{sec:eft_ml}, carry the EFT
interaction at the $Z\to\ell\ell$ vertex. For them, the ML score shifts can respond to the change of
$A_\ell$ but not to a change of the polarization fractions at production, and the
polarization-shape metric, which is built from the rates after a
selection that treats the two leptons alike, vanishes within the
statistical precision of the samples (Section~\ref{sec:ranking}).
With the insertion in production, the polarization composition itself
changes. Measured by the ratio of the largest to the smallest $R_i$,
the largest change comes from $c_{Hq3}$, with a ratio of 3.17, followed by $c_W$, $c_{HWB}$ and $c_{Hq1}$, with ratios of 1.30, 1.06 and 1.02, respectively. If the EFT interaction is included in
production and in both decays simultaneously, the amplitudes can
contain up to three insertions. The truncation at
$\mathcal{O}(1/\Lambda^2)$ then has to be controlled explicitly; at that
order the decays add a common normalization of the four configurations
and the change of $A_\ell$ described above. Samples generated with
$c_{HWB}=1\TeV^{-2}$ in production and in both decays confirm this.
Without a selection, their four rates exceed those of the samples with
$c_{HWB}=1\TeV^{-2}$ in production alone by the inclusive factor of the
$Z$ decay, $1.0317$, within the statistical uncertainties of
0.03--0.05\%, so the polarization fractions are unchanged, while the
forward--backward asymmetry of the $\ell^-$ in $W_TZ_T$ changes by a
factor $2.03\pm0.34$, against $A_\ell/A_{\ell,\mathrm{SM}}=1.87$.

\paragraph{Discriminating production operators.}
Among the production operators, the $Z$-pole constraints of
Section~\ref{sec:ewpo} leave room for $c_W$, which they do not constrain
at tree level, and for $c_{Hq3}$ along an unconstrained combination of
operators. Both raise the $WZ$ rate, but with a different helicity
structure: $c_{Hq3}$ enhances $W_LZ_L$ most strongly, while $c_W$
enhances $W_TZ_T$ and its interference is confined to the mixed
configurations (Figure~\ref{fig:lin_quad}). Without a selection, for the
same increase of the total rate, 12.7\% at $c_W=1\TeV^{-2}$ or
$c_{Hq3}=0.29\TeV^{-2}$, the $W_LZ_L$ fraction falls from 6.1\% to 5.5\%
with $c_W$ and rises to 8.4\% with $c_{Hq3}$. After the selection of
Section~\ref{sec:ranking}, which removes events with soft leptons, where
the EFT effects are smaller, the separation is larger: for the same
increase of the selected rate, 22\%, the $W_LZ_L$ fraction is 6.8\% with
$c_W$ and 13.5\% with $c_{Hq3}$, against 8.3\% in the SM. A measurement
of the joint polarization fractions therefore separates operators that
change the rate in the same way. It also isolates the linear $c_W$ term,
which is $-0.096$ and $-0.124$ in the mixed configurations
(Figure~\ref{fig:lin_quad}) but only $-0.019$ in the inclusive rate.

\subsection{Polarization-dependent SMEFT effects in the decay-vertex benchmarks}
\label{sec:eft_comparison}

We now turn to the benchmark samples that are used in the remainder of
this section. In these samples the EFT
interaction acts only at the $Z\to\ell\ell$ decay vertex (the third
definition of Section~\ref{sec:prod_vs_decay}), while the $WZ$
production subprocess and the $W$ decay are those of the SM. This can be
read off Table~\ref{tab:eftxs}: the operators that do not act at the
$Z\to\ell\ell$ vertex leave all four cross sections unchanged, among
them $c_{Hq3}$, which increases the $W_LZ_L$ rate by a factor of about
four when it is inserted in the production subprocess. The results of
Sections~\ref{sec:eft_comparison}--\ref{sec:ranking} therefore
characterize the response of the decay distributions; they should not be interpreted as changes of
the polarization fractions at production.

Table~\ref{tab:eftxs} lists the cross sections of the four joint
polarization configurations for the EFT benchmark samples and for the SM
reference sample, which is used to normalize the distributions below.
They are computed at LO with the setup of
Section~\ref{sec:event_generation}.
The cross sections are taken directly from the
\textsc{MadGraph5\_aMC@NLO} output, including the generation-level
cuts described in \ref{sec:observables}, without any
additional analysis-level selection.

\begin{table}[htbp]
\centering
\begin{tabular}{lcccc}
\hline
Sample &
$W_LZ_L$ &
$W_LZ_T$ &
$W_TZ_L$ &
$W_TZ_T$ \\
\hline
SM reference       & 0.02229 & 0.03439 & 0.03127 & 0.27437 \\
\hline
$c_{HWB}$          & 0.021774 & 0.033549 & 0.030511 & 0.267498 \\
$c_{H\Box}$        & 0.021105 & 0.032512 & 0.029573 & 0.259258 \\
$c_{HDD}$          & 0.021077 & 0.032475 & 0.029532 & 0.258861 \\
$c_{Hq3}$          & 0.021105 & 0.032512 & 0.029573 & 0.259258 \\
$c_{Hq1}$          & 0.021105 & 0.032512 & 0.029573 & 0.259258 \\
$c_{Hu}$           & 0.021105 & 0.032512 & 0.029573 & 0.259258 \\
$c_{Hd}$           & 0.021105 & 0.032512 & 0.029573 & 0.259258 \\
$c_{Hl3}$          & 0.021410 & 0.033003 & 0.030002 & 0.262993 \\
$c_{ll1}$          & 0.022404 & 0.034552 & 0.031393 & 0.275215 \\
$c_{\widetilde W}$ & 0.021105 & 0.032512 & 0.029573 & 0.259258 \\
$c_{HW}$           & 0.021105 & 0.032512 & 0.029573 & 0.259156 \\
\hline
\end{tabular}
\caption{
Cross sections in pb of the four joint polarization configurations for
the SM reference sample (first row) and for the benchmark samples with
the EFT interaction at the $Z\to\ell\ell$ decay vertex, at
$C_i/\Lambda^2=1~\mathrm{TeV}^{-2}$ (one operator per row). The EFT
entries are full SM+EFT$_6$ cross sections: they contain the SM
contribution, the interference and the squared dimension-6 term. The
operators $c_{H\Box}$, $c_{Hq3}$, $c_{Hq1}$, $c_{Hu}$, $c_{Hd}$ and
$c_{\widetilde W}$ do not act at the $Z\to\ell\ell$ vertex and give
identical entries, equal to the SM cross sections of the benchmark
samples; $c_{HW}$ gives the same entries within 0.04\%. These SM cross
sections are 5.6--5.8\% lower than those of the SM reference sample.
}
\label{tab:eftxs}
\end{table}

In addition to the integrated cross sections, we compare the SM and EFT predictions for the kinematic and angular observables introduced in Section~\ref{sec:observables}. The distributions are normalized using their corresponding cross sections, allowing changes in both the
normalization and kinematic dependence of the individual polarization
channels to be examined.

Each distribution is presented using a common multi-panel layout. The
main panel compares the SM and EFT predictions for the four polarization configurations. The ratio panels show the corresponding EFT-to-SM responses, making differences between the polarization channels directly visible.

\begin{figure}[htbp]
    \centering
    \includegraphics[width=0.48\textwidth]
    {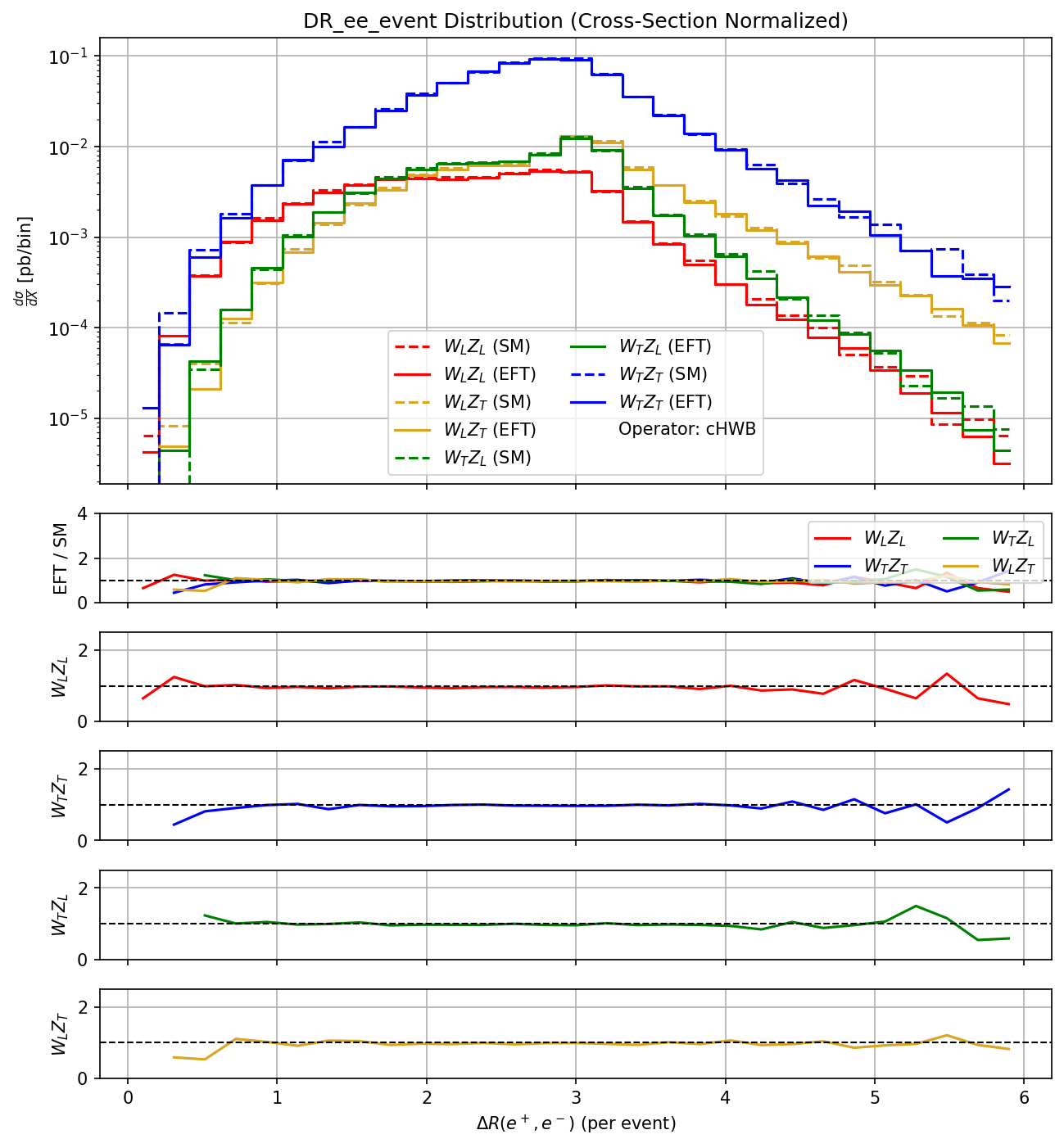}
    \includegraphics[width=0.48\textwidth]
    {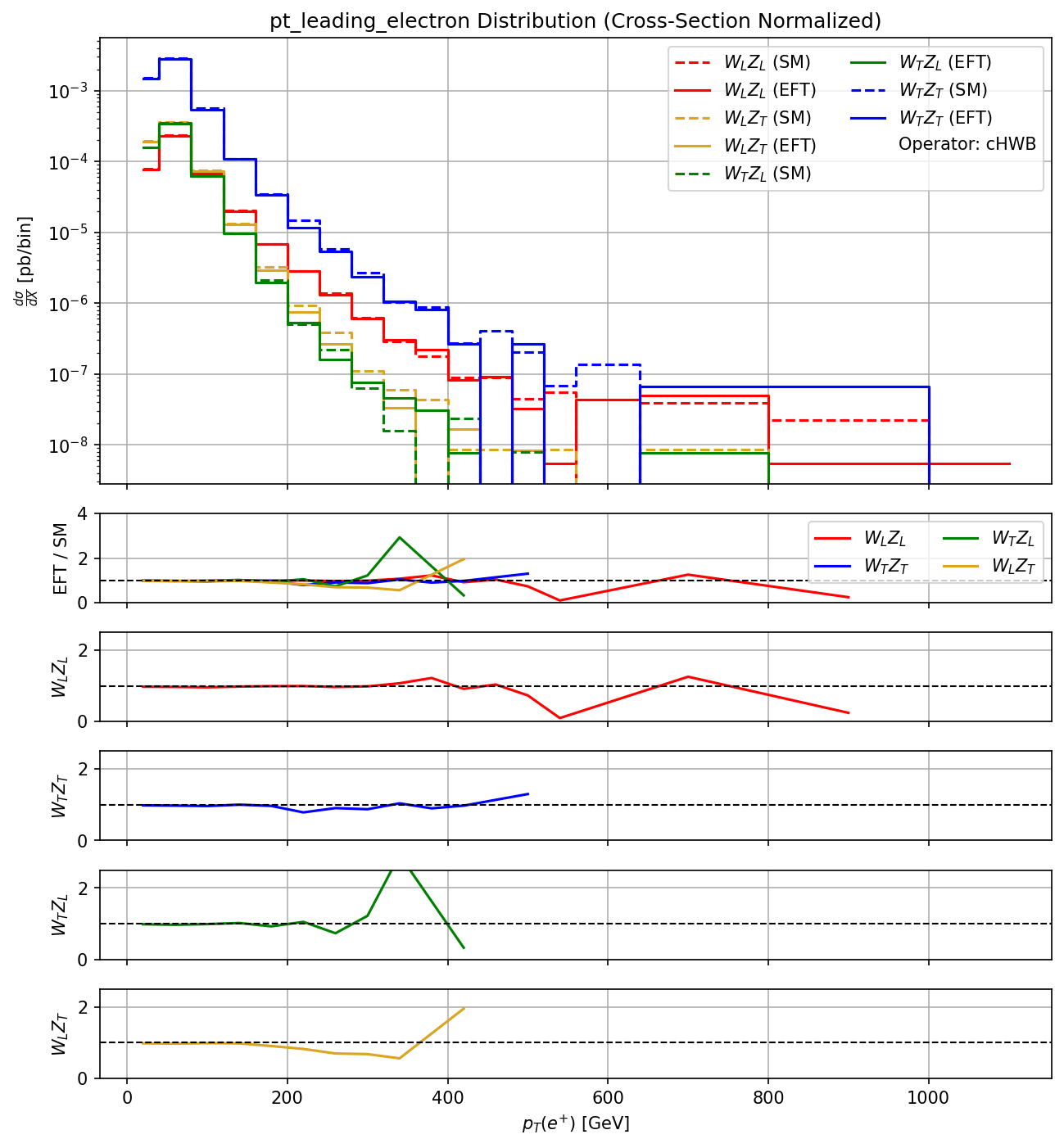}
    \caption{
    Distributions of selected observables in polarized $WZ$ production, comparing the SM reference with the EFT benchmark with $c_{HWB}=1\TeV^{-2}$. In this benchmark the EFT interaction acts only at the $Z\to\ell\ell$ decay vertex; the production subprocess and the $W$ decay are those of the SM. Dashed and solid lines correspond to the SM and EFT predictions, respectively, while the lower panels show the
    EFT-to-SM ratios for the individual polarization channels. The
    ratios also include the normalization offset between the SM
    reference and the SM limit of the benchmark samples discussed in
    Table~\ref{tab:eftxs}.
    }
    \label{fig:pol_compare_2}
\end{figure}

Representative distributions for the benchmark containing
$c_{HWB}$ are shown in Figure~\ref{fig:pol_compare_2}. As for all
benchmarks of this section, the EFT interaction acts only at the
$Z\to\ell\ell$ decay vertex.

The comparison illustrates that EFT interactions can modify both the
overall normalization and the kinematic distributions of the individual polarization channels. Individual distributions, however, provide only a partial view of the underlying polarization response. An operator may produce a sizeable deviation in a particular observable without strongly changing the relative contributions of the four polarization channels. Conversely, a modification of the polarization composition may be distributed across several observables.

To separate these effects systematically, we next construct a quantity
that directly measures differences in the EFT response of the four
polarization channels.

\subsection{Quantifying changes in the polarization composition}
\label{sec:pol_metric}

For each EFT benchmark, the relative response of polarization channel
$i$ is the ratio $R_i$ of Eq.~\eqref{eq:ratio}, the integrated EFT cross
section of that channel divided by the SM one.

If an EFT interaction affects all four polarization channels by the same relative amount, the values of $R_i$ are approximately equal. Such a
response corresponds predominantly to a common rate modification and
leaves the relative polarization composition approximately unchanged.

In contrast, differences among the four values of $R_i$ indicate that
the polarization channels respond differently to the EFT interaction.
This changes their relative contributions to the total $WZ$ rate and
therefore modifies the joint polarization composition.

To quantify this behavior, we define a polarization-shape
metric, $S_{\mathrm{pol}}$, as the standard deviation of
the logarithmic EFT-to-SM cross-section ratios across
the four polarization configurations:
\begin{equation}
S_{\mathrm{pol}} =
\sqrt{\frac{1}{4}\sum_i
\left(\ln R_i-\overline{\ln R}\right)^2},
\qquad
\overline{\ln R}=\frac{1}{4}\sum_i\ln R_i,
\label{eq:pol_metric}
\end{equation}
where the sum runs over the four polarization
configurations $i\in\{LL,LT,TL,TT\}$.

For the benchmark points of Section~\ref{sec:ranking}, the metric is evaluated from the fiducial cross sections of samples generated directly at each point, with an SM reference generated in the same way.

By construction, a larger value of $S_{\mathrm{pol}}$ corresponds to a
larger difference in the relative response of the polarization channels,
whereas a value close to zero corresponds to an approximately uniform
rescaling.

\subsection{Polarization-shape metric and sensitivity of the benchmark points}
\label{sec:ranking}

We evaluate the polarization-shape metric for a selection of EFT
benchmark points: single operators at
$C_i/\Lambda^2=1$ or $2\TeV^{-2}$, pairs of operators at
$(1,1)\TeV^{-2}$, and the operators $c_{Hl1}$ and $c_{He}$ of
Section~\ref{sec:smeft_setup} at $1\TeV^{-2}$, all with the EFT
interaction at the $Z\to\ell\ell$ vertex. For each polarization configuration and benchmark point,
$10^6$ events are generated directly at that point, in four
statistically independent runs of $2.5\times10^5$ events, with the
$Z$-decay insertion of Section~\ref{sec:prod_vs_decay} and the same
model, PDF set and scale choice as in Section~\ref{sec:observables}.
For $W_TZ_L$ at $c_{HDD}=c_{HWB}=1\TeV^{-2}$ one run stopped early, and
the sample has $7.5\times10^5$ events. The SM reference is generated in
the same way, so the ratios $R_i$ are free of the normalization offset
noted in Table~\ref{tab:eftxs}, and a second, independent SM
sample shows the size of the statistical fluctuations. To test the
effect of fiducial requirements discussed in
Section~\ref{sec:prod_vs_decay}, the cross sections $\sigma_i$ are
taken after requiring $p_T>20\GeV$ for the lepton from the $W$ boson
and $p_T>15\GeV$ for the leptons from the $Z$ boson, $|\eta|<2.5$ for
all three leptons, a transverse mass of the $W$ boson above $30\GeV$,
$81<m_{\ell\ell}<101\GeV$, $\Delta R>0.3$ between the lepton from the
$W$ boson and each lepton from the $Z$ boson, and $\Delta R>0.2$
between the leptons from the $Z$ boson. The uncertainties of the
fiducial cross sections combine the Monte Carlo integration uncertainty
and the number of selected events.

\begin{figure}[htbp]
\centering
\includegraphics[width=0.85\textwidth]
{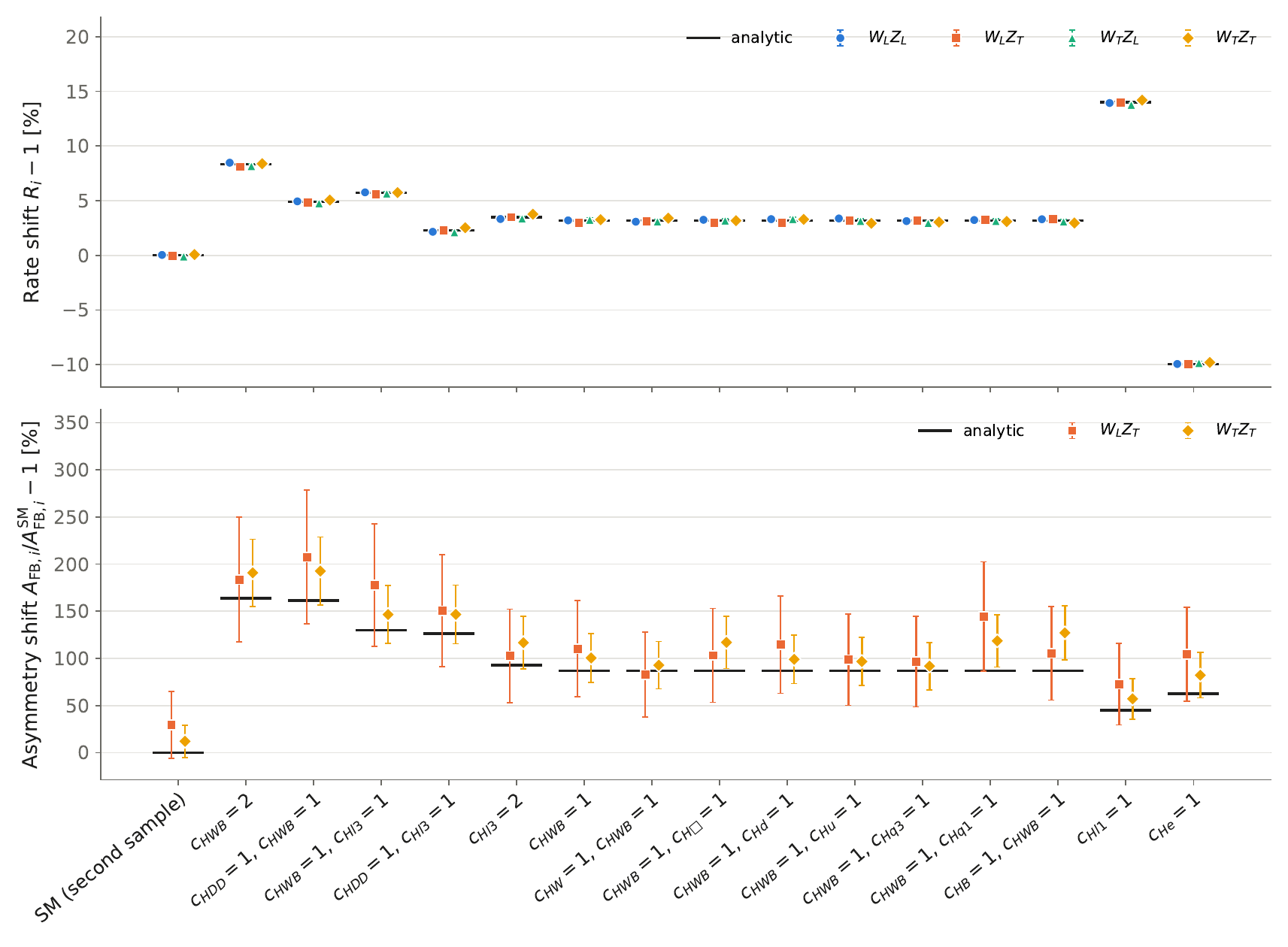}
\caption{
Changes of the rate (top) and of the lepton forward--backward asymmetry
(bottom) for EFT benchmark points with the EFT interaction at the
$Z\to\ell\ell$ vertex: single operators at $C_i/\Lambda^2=1$ or
$2\TeV^{-2}$, pairs of operators at $(1,1)\TeV^{-2}$, and $c_{Hl1}$ and
$c_{He}$ at $1\TeV^{-2}$. Each
polarization configuration and benchmark point is a statistically
independent sample of up to $10^6$ events, after the fiducial
requirements on the leptons given in the text; the leftmost points are
a second SM sample. Top: $R_i-1$, Eq.~\eqref{eq:ratio}, for the four
configurations. Bottom: $A_{\mathrm{FB},i}/A_{\mathrm{FB},i}^{\mathrm{SM}}-1$,
where $A_{\mathrm{FB},i}$ is the forward--backward asymmetry in
$\cos\theta^*$ of the $\ell^-$ from the $Z$ boson (in the $Z$ rest
frame, relative to the $Z$ direction in the $WZ$ center-of-mass frame),
for the two configurations with a transverse $Z$ boson; a longitudinal
$Z$ boson has none, Eq.~\eqref{eq:zdecay_angle}. Horizontal lines:
tree-level values
$(g_L^2+g_R^2)/(g_{L,\mathrm{SM}}^2+g_{R,\mathrm{SM}}^2)-1$ (top) and
$A_\ell/A_\ell^{\mathrm{SM}}-1$ (bottom), with the couplings of
Eq.~\eqref{eq:zcouplings}; for every configuration and for any
selection that treats the $\ell^-$ and the $\ell^+$ alike, both follow
from the exchange property of Section~\ref{sec:prod_vs_decay}. Error
bars: statistical uncertainties; the asymmetry shifts of all points
share the SM sample in the denominator. Pairs of $c_{HWB}$ with
operators that do not act at the $Z\to\ell\ell$ vertex coincide with
$c_{HWB}=1\TeV^{-2}$ alone.
}
\label{fig:sensitivity}
\end{figure}

For every benchmark point, $S_{\mathrm{pol}}$ lies between
$0.6\times10^{-3}$ and $1.7\times10^{-3}$; for the second SM sample it
is $0.7\times10^{-3}$. These are the values that statistical
fluctuations alone produce: in pseudo-experiments in which all four
$R_i$ are equal, with the uncertainties of the samples, the median of
$S_{\mathrm{pol}}$ is $1.4\times10^{-3}$, and every benchmark point
lies below the 95\% quantile. Without the fiducial requirements, the
values lie between $0.25\times10^{-3}$ and $0.52\times10^{-3}$, again
below the 95\% quantile of the pseudo-experiments, about
$0.56\times10^{-3}$. The EFT interaction at the $Z\to\ell\ell$ vertex
therefore rescales the four configurations by a common factor, as
expected from Section~\ref{sec:prod_vs_decay}: no benchmark point
changes the polarization composition by more than the statistical
fluctuations. With the EFT interaction in the production subprocess,
the four configurations respond differently
(Section~\ref{sec:prod_vs_decay}), and the metric is much larger: the
production samples of Section~\ref{sec:prod_vs_decay}, generated in the
same way, give $S_{\mathrm{pol}}=0.49$ for $c_{Hq3}$ and $0.15$ for
$c_W$ at $C_i/\Lambda^2=1\TeV^{-2}$ after the fiducial requirements, and
0.43 and 0.10 without them.

The benchmark points do change two other quantities, each by the same
factor in every configuration (Figure~\ref{fig:sensitivity}). The rate
changes by the factor $(g_L^2+g_R^2)/(g_{L,\mathrm{SM}}^2+g_{R,\mathrm{SM}}^2)$,
between $-10\%$ and $+14\%$ for these points, and the four configurations
reproduce this factor within their statistical uncertainties of about
$0.2\%$. The forward--backward asymmetry in $\cos\theta^*$ of the
$\ell^-$ from the $Z$ boson, which is proportional to $A_\ell$ for a
transverse $Z$ boson (Eq.~\eqref{eq:zdecay_angle}), changes by the
factor $A_\ell/A_\ell^{\mathrm{SM}}$, by $45$--$164\%$. In the SM this
asymmetry is small, $-0.009$ for $W_LZ_T$ and $-0.016$ for $W_TZ_T$
after the requirements above, because the two transverse helicities of
the $Z$ boson are produced at similar rates. The measured shifts agree
with the factor $A_\ell/A_\ell^{\mathrm{SM}}$ within their
uncertainties and differ from zero by about $3$--$5\sigma$ per point
for $W_TZ_T$ and $2$--$3\sigma$ for $W_LZ_T$. A longitudinal $Z$ boson
has no such asymmetry. For the metric as for the rate and the
asymmetry, the pairs of $c_{HWB}$ with operators that do not act at the
$Z\to\ell\ell$ vertex give results consistent with
$c_{HWB}=1\TeV^{-2}$ alone. The operators $c_{Hl1}$ and $c_{He}$, which
act only in the $Z$ decay, behave in the same way: their rates change by
$+14\%$ and $-10\%$ in all four configurations, and their values of
$S_{\mathrm{pol}}$, $1.3\times10^{-3}$ and $0.7\times10^{-3}$, are
consistent with statistical fluctuations.

\section{Polarization information from final-state kinematics at parton level}
\label{sec:ml}

The polarization-resolved comparison in Section~\ref{sec:eft_pol}
relies on samples generated with definite polarization labels.
Experimentally, the polarization state of an individual event is not
directly measured; instead, polarization information is encoded
statistically in the kinematic and angular correlations of the decay
products.

We therefore investigate whether the final-state observables
introduced in Section~\ref{sec:observables} contain sufficient
information to reconstruct the polarization structure. We first test
this using a binary classification problem and subsequently construct
boson-level polarization scores that can be applied to the EFT
benchmark samples.

\subsection{Binary polarization classification}
\label{sec:binary}

\begin{figure}[htbp]
\centering
\includegraphics[width=0.65\linewidth]
{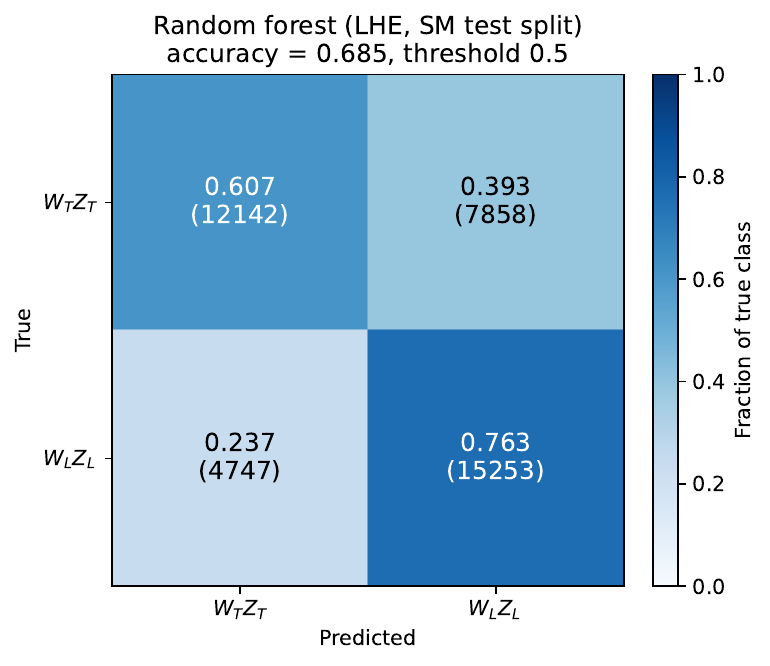}
\caption{The classifier is trained on SM parton-level samples and evaluated on an independent SM test set. Reconstruction-level results are discussed separately in Section~\ref{sec:shower_stability}.
Each cell shows the normalized fraction of events, with the corresponding number of events in parentheses.
}
\label{fig:pol_ml_confusion}
\end{figure}

As a proof of principle, a Random Forest classifier~\cite{Breiman:2001hzm},
as implemented in scikit-learn~\cite{Pedregosa:2011ork}, is trained to
distinguish fully longitudinal $W_LZ_L$ production from fully
transverse $W_TZ_T$ production. The classifier is trained
exclusively on separately polarized SM samples and therefore
contains no information about the EFT benchmark points.
Training weights are applied to improve the separation between
the two polarization classes. Since the unpolarized SM sample is not used for training,
interferences between polarization states are ignored at this stage.
The input features are the constructed kinematic and angular
observables described in Section~\ref{sec:observables}. These variables encode correlations among the final-state particles that can carry information about the polarization states of the parent gauge bosons.
Figure~\ref{fig:pol_ml_confusion} shows the normalized confusion matrix for the binary classifier.

On the held-out SM sample, the classifier correctly identifies 76\% of
the $W_LZ_L$ events and 61\% of the $W_TZ_T$ events. The overall
performance is measured by the area under the receiver operating
characteristic (ROC) curve, the AUC~\cite{Fawcett:2006}. The ROC curve
gives the fraction of correctly identified $W_LZ_L$ events as a
function of the fraction of $W_TZ_T$ events identified as $W_LZ_L$, as
the threshold on the classifier output is varied. The AUC is 0.5 for a
classifier without discriminating power and 1 for a perfect separation;
here it is 0.776. Although
substantial overlap remains between the two classes, the classification performance demonstrates that the selected parton-level kinematic observables contain information that can statistically discriminate between the two polarization configurations.

\begin{figure}[htbp]
\centering
\includegraphics[width=0.7\linewidth]
{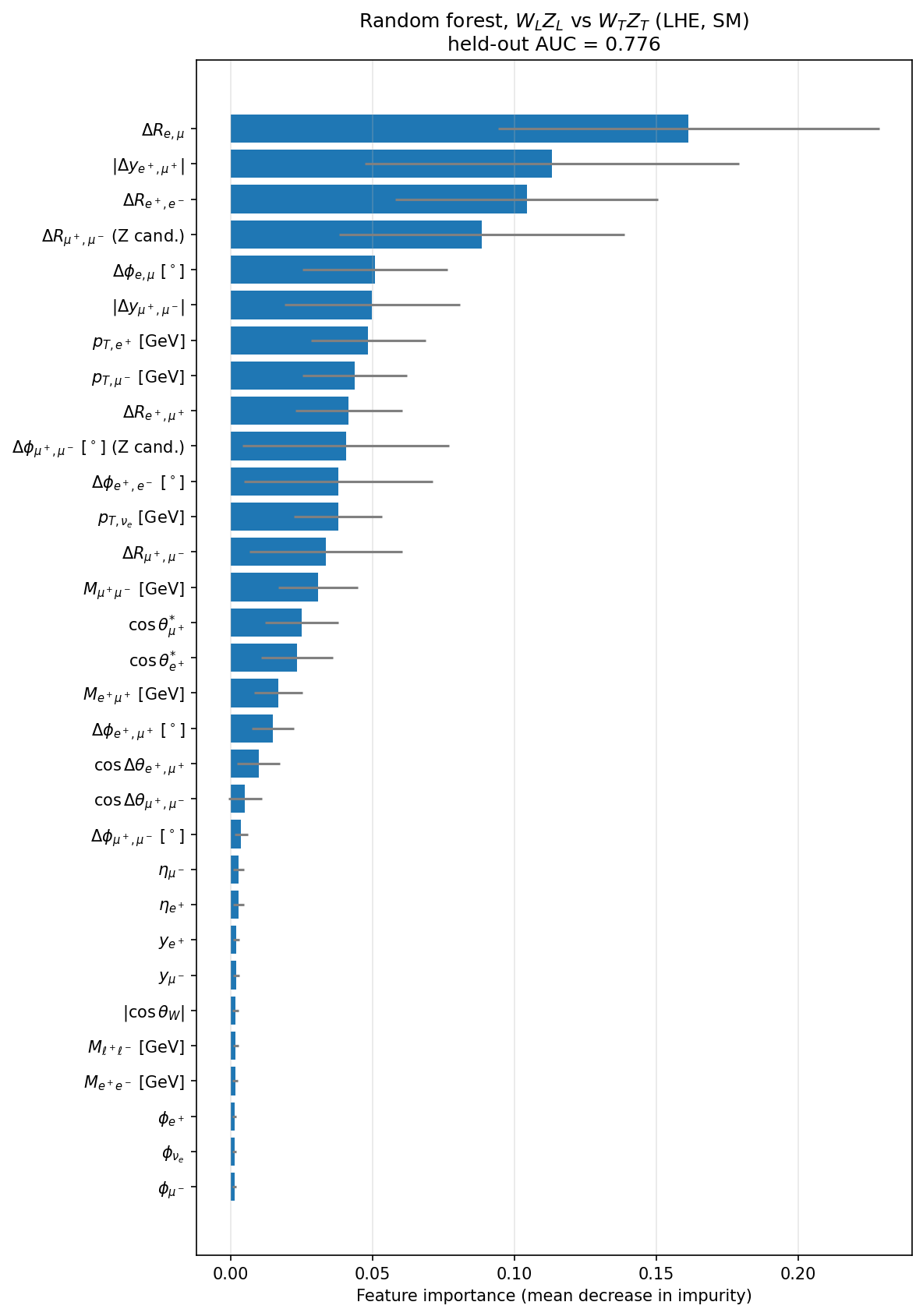}
\caption{ Feature-importance ranking obtained from the Random Forest polarization classifier. The ranking refers to the parton-level SM classifier; reconstruction-level inputs are discussed in Section~\ref{sec:shower_stability}.}
\label{fig:pol_ml_features}
\end{figure}

To identify which observables contribute most strongly to the
classification, we examine the feature importance of the trained model, shown in Figure~\ref{fig:pol_ml_features}.

Angular observables, including rapidity differences, angular distances, and azimuthal-angle differences between the final-state leptons, are among the most influential inputs. In particular, the rapidity separation between the positively charged leptons originating from the $W$ and $Z$ decays, $|\Delta y_{e^+,\mu^+}|$, is found to be among the most discriminating features.
This result is consistent with polarization information being encoded
in correlations among the decay products. The binary classifier
therefore provides a proof of principle that the selected event
kinematics contain polarization-sensitive information.

\subsection{Boson-level polarization reconstruction}
\label{sec:boson_pol}

The binary $W_LZ_L$--$W_TZ_T$ classification does not retain the full
polarization information of the $WZ$ system. In particular, the
physical final state contains the four configurations of
Eq.~\eqref{eq:polstates}, and the mixed configurations contain information about the polarization of the individual gauge bosons.

Furthermore, SMEFT interactions can affect the polarization-dependent
kinematics of the $W$ and $Z$ bosons differently. A single
longitudinal-versus-transverse classifier would not retain this
boson-specific information.

We therefore employ a deep neural network with two output nodes,
$P(W_L)$ and $P(Z_L)$, designed to estimate longitudinal-polarization
scores for the $W$ and $Z$ bosons independently. The network is trained
on the four separately polarized SM samples. The target of $P(W_L)$
is 1 for events from the $W_LZ_L$ and $W_LZ_T$ samples and 0 for
those from the $W_TZ_L$ and $W_TZ_T$ samples, while the target of
$P(Z_L)$ is 1 for $W_LZ_L$ and $W_TZ_L$ events and 0 for
$W_LZ_T$ and $W_TZ_T$ events.

The network is implemented in Keras~\cite{Chollet:2015keras} and uses
the standardized kinematic and angular observables
described in Section~\ref{sec:observables} as input features.
It consists of four fully connected hidden layers with 256, 128,
64, and 32 nodes, respectively, using ReLU activation functions.
Batch normalization~\cite{Ioffe:2015bn} and dropout~\cite{Srivastava:2014dropout}
(with a rate of 0.3) are applied after the first
three hidden layers, while the two output nodes use sigmoid
activations. The model is trained using binary cross-entropy loss
and the Adam optimizer~\cite{Kingma:2014vow} with a learning rate of $10^{-3}$,
a batch size of 256, and a maximum of 100 epochs, with early
stopping based on validation loss.

\subsection{EFT-induced shifts in polarization scores}
\label{sec:eft_ml}

Having established a method for extracting boson-specific polarization
information from the event kinematics, we apply the trained network to
the EFT benchmark samples.

The network is trained exclusively on polarized SM samples and is
subsequently applied, without further training, to the EFT samples.
The network has no direct exposure to EFT events during training.

The network provides two primary outputs,
\begin{equation}
    P(W_L), \qquad P(Z_L),
\end{equation}
which characterize the longitudinal-polarization response of the
individual gauge bosons. From these two outputs, three joint-polarization
scores are constructed as
\begin{align}
    P_{LL}
    &=
    P(W_L)P(Z_L),
    \\
    P_{TT}
    &=
    \left[1-P(W_L)\right]
    \left[1-P(Z_L)\right],
    \\
    P_{\mathrm{mixed}}
    &=
    P(W_L)\left[1-P(Z_L)\right]
    +
    \left[1-P(W_L)\right]P(Z_L).
\end{align}
The quantities $P_{LL}$, $P_{TT}$, and $P_{\mathrm{mixed}}$ are
therefore deterministic functions of the two primary network outputs
and should not be interpreted as independent polarization
measurements.

The model is trained on an SM sample of about $2.1\times10^6$ events,
which is divided into a training sample ($1.66\times10^6$ events) and a
held-out sample ($4.1\times10^5$ events) by an $80/20$ split,
stratified by polarization state. The held-out sample is used for
validation and early stopping.
On the held-out SM validation sample, the two outputs achieve
AUC values of approximately $0.69$ and $0.71$ for the $W$- and
$Z$-polarization targets, respectively. The trained model and the
preprocessing determined from the SM training sample are subsequently
applied unchanged to two sets of EFT samples: twelve benchmark points
with the EFT interaction in the $WZ$ production ($2.5\times10^7$ events
in total) and fifteen benchmark points with the EFT interaction in the
$Z\to\ell\ell$ decay ($3.1\times10^7$ events), with about $2\times10^6$
events per point.

To quantify the response of the SM-trained network to EFT effects, the mean value of each polarization score
in an EFT sample is compared with the corresponding mean value in an
independent SM sample of about $2.1\times10^6$ events, generated with
the same settings as the EFT samples and not used in the training;
separate SM samples are used for the production and the decay sets.
For a given score $s$, we define the EFT-induced shift as:
\begin{equation}
    \Delta s
    =
    \langle s\rangle_{\mathrm{EFT}}
    -
    \langle s\rangle_{\mathrm{SM}},
    \label{eq:score_shift}
\end{equation}
where $\langle s\rangle_{\mathrm{EFT}}$ and
$\langle s\rangle_{\mathrm{SM}}$ denote the mean score in the EFT
sample and in the SM reference sample, respectively. The shift is
computed separately in each of the four generated polarization states
and then averaged with equal weight, so that differences in the
polarization composition of the samples do not enter. $\Delta s$
therefore measures the response of the classifier to the EFT-induced
changes of the kinematics within each polarization state.

\begin{figure}[htbp]
\centering
\includegraphics[width=\linewidth]
{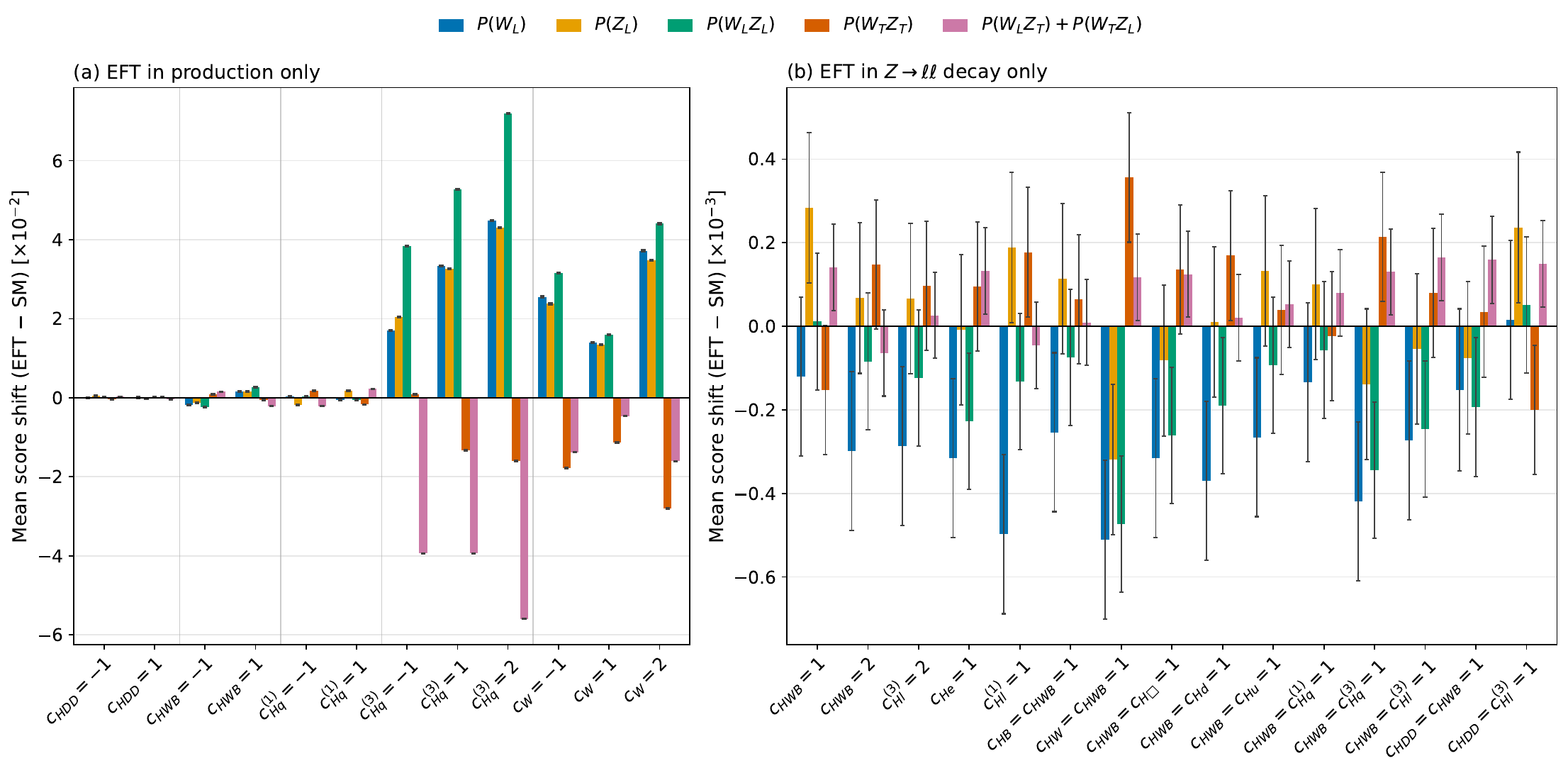}
\caption{
Shifts $\Delta s$ of the mean polarization scores of the SM-trained
network, Eq.~\eqref{eq:score_shift}, for EFT samples with the
dimension-six operators inserted (a) only in the $WZ$ production and
(b) only in the $Z\to\ell\ell$ decay. The values of the Wilson
coefficients are given on the horizontal axis; all others are set to
zero. Each shift is measured against an independent SM sample that was
not used in the training. The shift is computed separately in each of
the four generated polarization states and averaged with equal weight.
The error bars show the $\pm1\sigma$ statistical uncertainties. The
points within a panel share one SM reference sample, so their
uncertainties are correlated. Note the different vertical scales
($\times10^{-2}$ in (a), $\times10^{-3}$ in (b)).
}
\label{fig:eft_score_shift}
\end{figure}

Figure~\ref{fig:eft_score_shift} shows the resulting shifts $\Delta s$
for the benchmarks with the EFT interaction in the production (a) and
in the $Z\to\ell\ell$ decay (b).

To assess the size of the shift relative to the statistical variation
of the two samples, we also define the significance of the mean-score shift
as
\begin{equation}
    Z_{\mathrm{shift}}
    =
    \frac{
        \Delta s
    }{
        \sqrt{
        \frac{\sigma_{\mathrm{EFT}}^2}{N_{\mathrm{EFT}}}
        +
        \frac{\sigma_{\mathrm{SM}}^2}{N_{\mathrm{SM}}}
        }
    },
    \label{eq:score_shift_significance}
\end{equation}
where $\sigma_{\mathrm{EFT}}$ and $\sigma_{\mathrm{SM}}$ denote the
standard deviations of the corresponding score distributions, and
$N_{\mathrm{EFT}}$ and $N_{\mathrm{SM}}$ are the respective numbers
of events. The denominator in
Eq.~\eqref{eq:score_shift_significance} is therefore the combined
standard error on the difference between the two sample means. It is
evaluated in each polarization state, and the uncertainties of the four
states are combined in quadrature when the shifts are averaged.

With this convention, a positive value of $\Delta s$ corresponds to an
increase in the mean value of the corresponding score relative to the
SM reference, while a negative value corresponds to a decrease.

The two sets of benchmarks behave very differently. With the EFT
interaction in the production, Figure~\ref{fig:eft_score_shift}(a),
the shifts are clearly resolved. They are dominated by $c_{Hq3}$ and
$c_{W}$, with shifts of a few $\times10^{-2}$, an order of magnitude
larger than for $c_{HDD}$, $c_{HWB}$ and $c_{Hq1}$. For $c_{Hq3}$ and
$c_{W}$, the values $\pm1$ give shifts of the same sign, which shows
that the quadratic EFT contributions dominate.

With the EFT interaction in the $Z\to\ell\ell$ decay,
Figure~\ref{fig:eft_score_shift}(b), the shifts are about two orders of
magnitude smaller and none exceeds $3\sigma$, comparable to the
fluctuations observed between independent SM samples. This is the
expected result: the EFT interaction in the decay leaves the kinematics
of the $WZ$ production unchanged and modifies only the angular
distribution of the $Z$ decay leptons through $A_\ell$
(Section~\ref{sec:prod_vs_decay}), to which the classifier is only
weakly sensitive.

The shifts in Figure~\ref{fig:eft_score_shift}(a) cannot be translated
directly into a change of the polarization fractions. Since they are
computed within fixed polarization states, they reflect how the
operators change the kinematics within each polarization
configuration. The response of the SM-trained classifier therefore has
to be calibrated for each operator before a score shift can be
translated into a change of the polarization fractions.

\section{Polarization reconstruction after parton showering and detector simulation}
\label{sec:shower_stability}

The preceding machine-learning results are obtained from parton-level
samples without parton showering or detector simulation. In a
measurement, the $WZ$ system recoils against initial-state radiation,
the leptons are subject to acceptance, isolation and resolution effects,
and the neutrino reconstruction of Section~\ref{sec:observables} has to
use the measured missing transverse momentum instead of the true
neutrino momentum. The recoil affects the inputs that are most
important for the classifiers: rapidity differences are invariant under
boosts along the beam axis, but not under the transverse boost of the
$WZ$ system, and the same holds for the angular distances between the
leptons. We therefore repeat the classification with the merged
0+1-jet samples of Section~\ref{sec:event_generation} after parton
showering with \textsc{Pythia8}~\cite{Bierlich:2022pfr} and detector
simulation with \textsc{Delphes}~\cite{deFavereau:2013fsa}, referred to
as reconstruction level in the following. These samples are a separate
generation, in which $WZ$ and $WZ$+jet events are merged; they are not
the parton-level samples of Section~\ref{sec:ml} with an additional
$WZ$+jet sample. Because the input variables
differ between the two levels, this comparison tests whether
polarization discrimination remains possible with additional radiation
and reconstructed observables; it does not isolate shower or detector
effects. Events are required to contain exactly three charged leptons
(electrons or muons), each with $p_T>7~\mathrm{GeV}$ and
$|\eta|<2.5$, with the leading lepton satisfying
$p_T>20~\mathrm{GeV}$. At least one same-flavor
opposite-sign lepton pair is required. The pair with
invariant mass closest to the $Z$-boson mass is selected
as the $Z$ candidate and must satisfy
$|m_{\ell\ell}-m_Z|<15~\mathrm{GeV}$.
Jets reconstructed by \textsc{Delphes} are considered
if they satisfy $p_T>25~\mathrm{GeV}$ and
$|\eta|<4.5$. These requirements are used to
construct jet-related observables and do not impose an additional event selection.

The neutrino is reconstructed with the prescription of Section~\ref{sec:observables}, with the missing transverse momentum of
the detector simulation in place of the true transverse momentum of the
neutrino.

\begin{figure}[htbp]
\centering
\includegraphics[width=0.45\linewidth]
{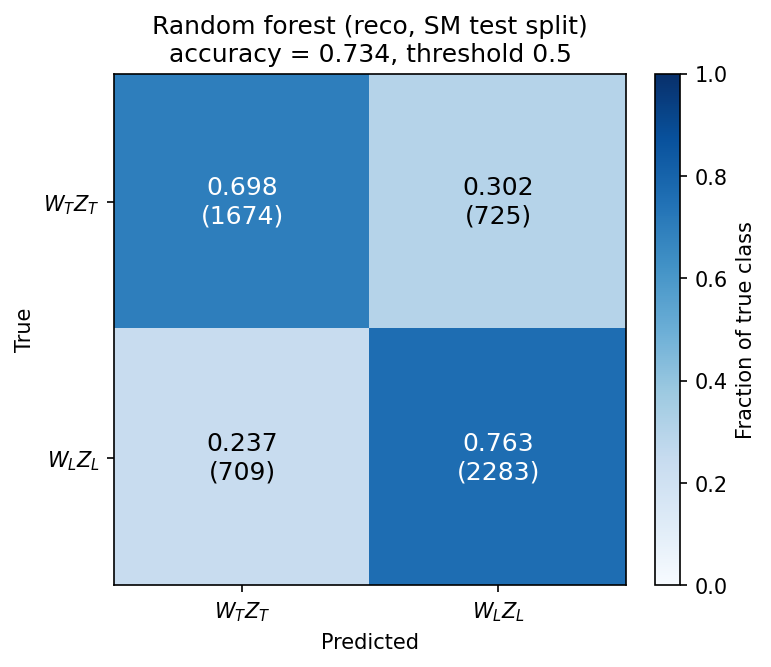}
\includegraphics[width=0.45\linewidth]
{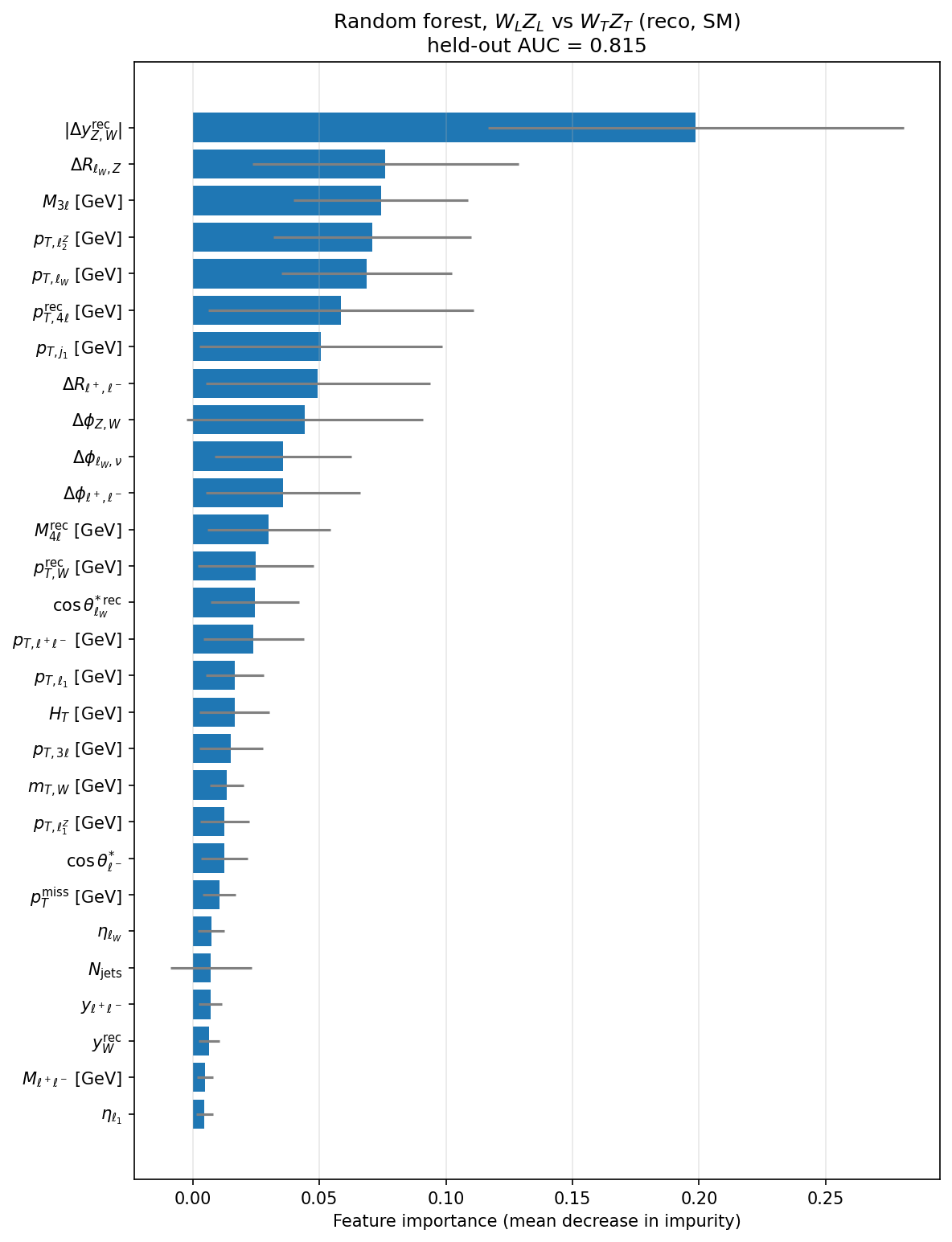}

\caption{
Random Forest classifier for $W_LZ_L$ versus $W_TZ_T$ at reconstruction
level, using the merged 0+1-jet samples after parton showering and
detector simulation, trained and evaluated on SM samples.
Left: normalized confusion matrix on the held-out sample,
with the numbers of events in parentheses.
Right: feature importance (mean decrease in impurity),
with error bars representing the standard deviation of
feature importance across the 300 individual trees
of the Random Forest.
The corresponding parton-level results are shown in
Figures~\ref{fig:pol_ml_confusion}
and~\ref{fig:pol_ml_features}.
}

\label{fig:shower_rf}
\end{figure}

For the binary $W_LZ_L$--$W_TZ_T$ classification, a Random Forest is
trained on the SM samples at reconstruction level:
Figure~\ref{fig:shower_rf} shows its confusion matrix and its feature
importance. On the held-out SM sample the area under the ROC curve (AUC)
is 0.815, and the classifier identifies 76.3\% of the $W_LZ_L$ events
and 69.8\% of the $W_TZ_T$ events correctly. For the parton-level
classifier of Section~\ref{sec:binary} the corresponding numbers are
0.776, 76.3\% and 60.7\%. The two polarization configurations thus
remain distinguishable after the parton shower and the detector
simulation, with a slightly higher AUC than at parton level. These numbers
do not isolate the effect of the shower and of the detector, however,
because the two classifiers use different inputs. At parton level they are
lepton-level observables and the true neutrino momentum. At
reconstruction level they include, in addition, observables of the
reconstructed $W$ and $Z$ bosons and of the hadronic activity. The most
important input at reconstruction level is the rapidity difference
between the reconstructed bosons, $|\Delta y^{\mathrm{rec}}_{Z,W}|$,
followed by the angular distance between the lepton from the $W$ decay
and the $Z$ boson, whereas at parton level the angular distances and the
rapidity difference $|\Delta y_{e^+,\mu^+}|$ between the leptons rank
highest (Figure~\ref{fig:pol_ml_features}). At both levels the
classification is therefore driven by the angular and rapidity
separation between the decay products of the two bosons. The transverse
momenta of the leading jet and of the reconstructed $WZ$ system, which
are absent or zero at parton level, carry about 11\% of the total feature
importance at reconstruction level. The classifier thus makes partial
use of the hadronic recoil, whose description depends on the merging
and on the parton shower; its sensitivity to these settings has not yet
been tested.

For the boson-level scores, the two-output network is retrained on the
SM samples at reconstruction level, with $4.35\times10^5$ training
events (80\% of $5.4\times10^5$), and applied unchanged to the EFT
samples at the same level. On the held-out SM sample at reconstruction
level the two outputs reach AUC values of
$W_{L}:0.72$ and $Z_{L}:0.73$, compared with $W_{L}:0.69$ and $Z_{L}:0.71$ at
parton level.

\begin{figure}[htbp]
\centering
\includegraphics[width=\linewidth]
{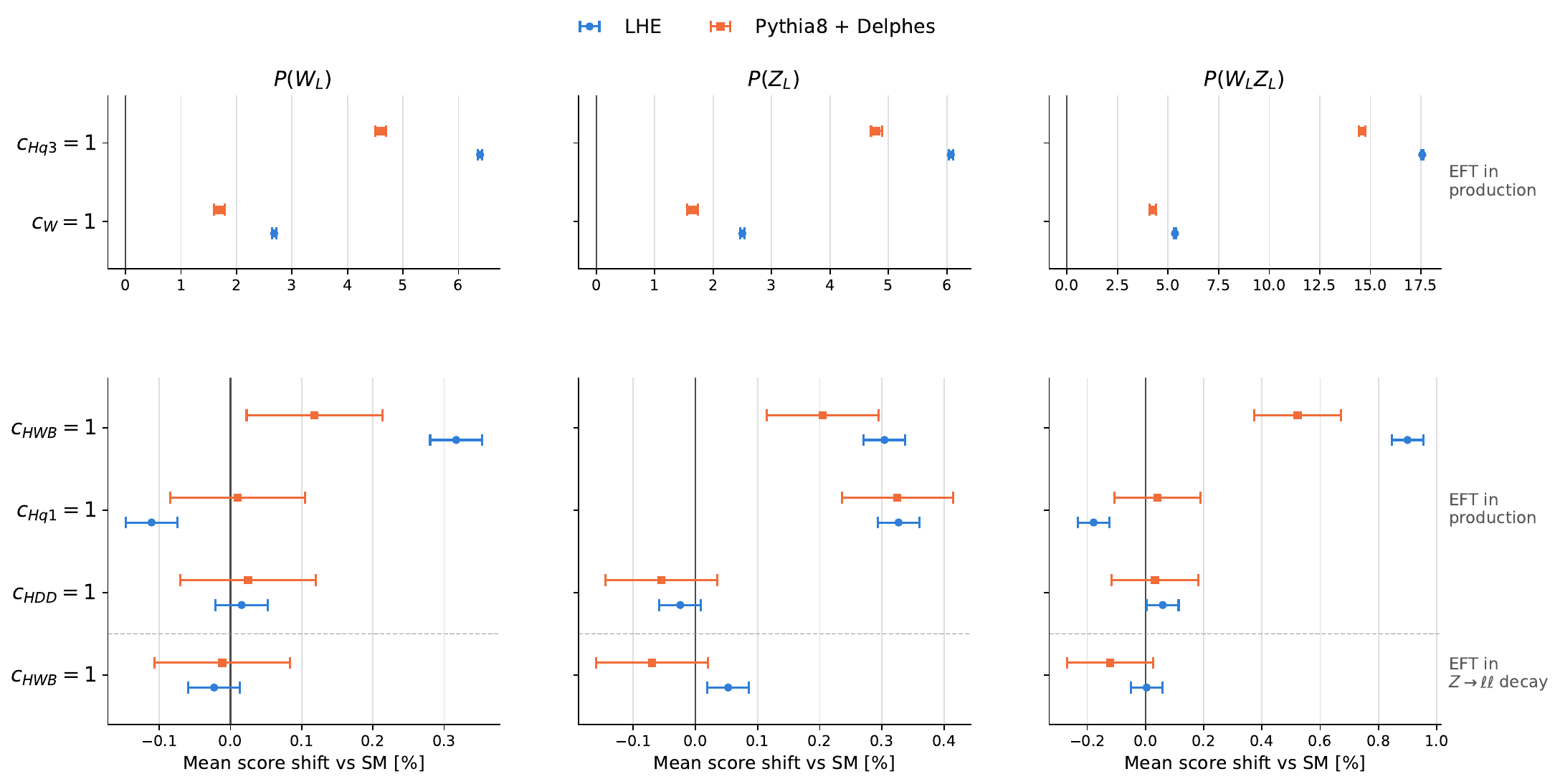}
\caption{
Relative shifts $\Delta s/\langle s\rangle_{\mathrm{SM}}$ of the mean
scores $P(W_L)$, $P(Z_L)$ and $P_{LL}$ (labeled $P(W_LZ_L)$) of the
SM-trained two-output network, Eq.~\eqref{eq:score_shift}, after
MLM-merged \textsc{Pythia8} showering and \textsc{Delphes} detector
simulation (orange squares), compared with the parton-level (LHE)
results of Section~\ref{sec:eft_ml} (blue circles). At each level the
network is trained on the SM sample of that level, and each EFT point
is compared with an independent SM sample of the same level. The shift
is computed in each of the four polarization states and averaged with
equal weight. Error bars: $\pm1\sigma$ statistical uncertainties.
Top row: $c_{Hq3}$ and $c_W$ with the EFT interaction in the $WZ$
production, whose shifts are one to two orders of magnitude larger than
the others. Bottom row, on a finer scale: the remaining production
benchmarks (above the dashed line) and $c_{HWB}$ with the EFT
interaction only in the $Z\to\ell\ell$ decay (below it).
}
\label{fig:shower_score_shift}
\end{figure}

At reconstruction level, the EFT samples are the production benchmarks
of Section~\ref{sec:eft_ml} at $C_i/\Lambda^2=1\TeV^{-2}$, and
$c_{HWB}=1\TeV^{-2}$ with the EFT interaction in the $Z\to\ell\ell$
decay. Each is compared with an independent SM sample of the same
level, and, as in Section~\ref{sec:eft_ml}, the shifts are computed in
each polarization state and averaged with equal weight.
Figure~\ref{fig:shower_score_shift} compares the relative shifts
$\Delta s/\langle s\rangle_{\mathrm{SM}}$, with $\Delta s$ of
Eq.~\eqref{eq:score_shift}, at parton and reconstruction level.

The large shifts of the production operators survive the parton shower
and the detector simulation. For $c_{Hq3}=1\TeV^{-2}$, the shift of
$P_{LL}$ is 17.6\% at parton level and 14.6\% at reconstruction level,
where it corresponds to 90 standard deviations; for $c_W=1\TeV^{-2}$ it
is 5.3\% and 4.2\% (27 standard deviations). These significances
reflect the Monte Carlo statistical uncertainties and do not represent
the expected experimental sensitivity. For these two operators
the shifts of the three scores at reconstruction level keep 63--83\% of
their parton-level size (Figure~\ref{fig:shower_score_shift}, top
row). The smaller effects are shown on a finer scale in the bottom row.
Among these, $c_{HWB}$ in
production shifts $P_{LL}$ by 0.52\% at reconstruction level
($3.5\sigma$), against 0.90\% at parton level, and $c_{Hq1}$ shifts
$P(Z_L)$ by 0.33\% at both levels ($3.6\sigma$ at reconstruction
level). The small negative shifts of $P(W_L)$ and $P_{LL}$ that
$c_{Hq1}$ gives at parton level, of about $3\sigma$, are not
significant at reconstruction level. For $c_{HDD}$ in production and
for $c_{HWB}$ in the $Z$ decay, all shifts are consistent with zero at
both levels, with $|Z_{\mathrm{shift}}|<1.6$. The difference between an
EFT interaction in the production and in the $Z$ decay found at parton
level is therefore also observed at reconstruction level.

The statistical uncertainties at reconstruction level are about 2.7
times larger than at parton level, because only 21--28\% of the merged
events pass the selection. The two independent SM samples at
reconstruction level agree within $0.2\sigma$. As at parton level, the
shifts are computed within fixed polarization states and therefore
measure the response of the classifier to the EFT-induced changes of
the kinematics within each state, not a change of the polarization
fractions (Section~\ref{sec:eft_ml}). The comparison shows that this
response, and the difference between production and decay insertions,
are stable under merging, parton showering and detector simulation.

\section{Constraints from $Z$-pole precision observables}
\label{sec:ewpo}

Ten of the operators in Table~\ref{tab:dim6} modify the couplings of
the $Z$ boson to fermions at tree level. They are therefore constrained
by the electroweak precision observables (EWPO) measured at the $Z$
pole at LEP and SLC~\cite{ALEPH:2005ab}. To put the benchmark value $C_i/\Lambda^2=1\TeV^{-2}$ and the
results of Section~\ref{sec:prod_vs_decay} into context, we evaluate
these constraints at LO, keeping the linear and the quadratic terms in
the Wilson coefficients, in the same setup as the event samples. We
consider the eight operators $c_{HDD}$, $c_{HWB}$, $c_{Hl3}$, $c_{ll1}$,
$c_{Hq3}$, $c_{Hq1}$, $c_{Hu}$ and $c_{Hd}$; the operators $c_{Hl1}$
and $c_{He}$, which act only in the $Z\to\ell\ell$ decay, are
restricted by the same fit, applied to one of them at a time, to
$|C_i/\Lambda^2|\lesssim0.015\TeV^{-2}$.

\paragraph{Predictions.}
The predictions are built from the tree-level couplings of
Eqs.~\eqref{eq:zcouplings}--\eqref{eq:direct_shifts} in
Section~\ref{sec:smeft_setup}. The partial widths, $\Gamma_f\propto (g^f_L)^2+(g^f_R)^2$, and the asymmetry
parameters,
$A_f=[(g^f_L)^2-(g^f_R)^2]/[(g^f_L)^2+(g^f_R)^2]$, are built from them,
and each observable is expanded to second order,
\begin{equation}
O(c)=O^{\mathrm{SM}}+\sum_i a_i\,c_i+\sum_{i\le j} b_{ij}\,c_i c_j .
\label{eq:ewpo_param}
\end{equation}
The coefficients $a_i$ and $b_{ij}$ are evaluated at tree level, while
$O^{\mathrm{SM}}$ is the SM prediction of
Ref.~\cite{ParticleDataGroup:2022pth}. The linear fit keeps only the
$a_i$. The remaining operators of Table~\ref{tab:dim6}, $c_W$,
$c_{\widetilde W}$, $c_{HW}$ and $c_{H\Box}$, do not contribute at this
order. As a check, the linear coefficients reproduce the LO results of
Ref.~\cite{Dawson:2019clf} when the $\{\alpha,\GF,M_Z\}$ input scheme of
that reference is used, and the $Z\to\ell\ell$ rate factors reproduce
the cross-section ratios of Table~\ref{tab:eftxs} to within 0.1\%. The
coefficients are listed in Appendix~\ref{app:ewpo_coefficients}.

\paragraph{Data and fit.}
We use twelve observables. The total width $\Gamma_Z$, the hadronic
peak cross section $\sigma^0_{\mathrm{had}}$, the ratio $R^0_\ell$ and
the leptonic forward--backward asymmetry $A^{0,\ell}_{\mathrm{FB}}$ are
taken from the LEP combination with lepton universality, including the
updated luminosity determination~\cite{Janot:2019oyi}. The leptonic
asymmetry parameter $A_\ell$ is taken from SLD and from the $\tau$
polarization at LEP, and the heavy-flavor observables $R^0_b$, $R^0_c$,
$A^{0,b}_{\mathrm{FB}}$, $A^{0,c}_{\mathrm{FB}}$, $A_b$ and $A_c$ from
the LEP and SLD combination~\cite{ALEPH:2005ab}. The published
correlations are included, and the uncertainties of the SM predictions
are added in quadrature. The SM point has $\chi^2=13.1$ for the
twelve observables. Intervals at 95\% CL correspond to
$\Delta\chi^2=3.84$.

\begin{figure}[htbp]
\centering
\includegraphics[width=0.95\textwidth]
{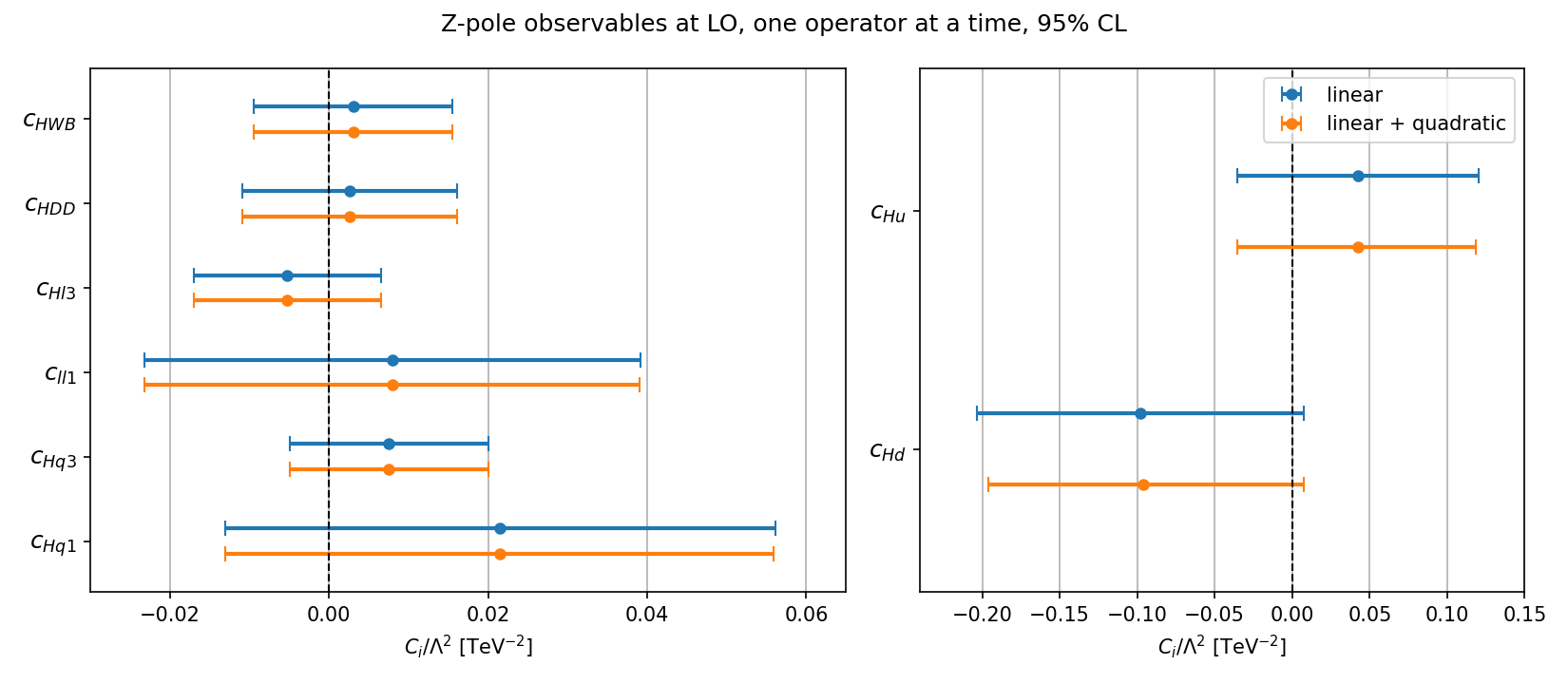}
\caption{
Best-fit values and 95\% CL intervals on $C_i/\Lambda^2$ from the
$Z$-pole observables at LO, varying one operator at a time, with linear
and with linear-plus-quadratic predictions. The two panels use
different horizontal scales.
}
\label{fig:ewpo_intervals}
\end{figure}

\paragraph{One operator at a time.}
Table~\ref{tab:ewpo_limits} and Figure~\ref{fig:ewpo_intervals} show the
intervals obtained when a single Wilson coefficient is varied. They are
the result of our own fit of the tree-level predictions described above
to the twelve $Z$-pole measurements; they are not taken from the
literature, and no event samples enter the fit. The polarized $WZ$
samples are used only in the last column of
Table~\ref{tab:ewpo_limits}, which translates the intervals into changes
of the polarized rates with the coefficients of
Eq.~\eqref{eq:lin_quad}. The
$Z$-pole data restrict the coefficients to
$|C_i/\Lambda^2|\lesssim 0.01$--$0.04\TeV^{-2}$ for $c_{HWB}$, $c_{HDD}$,
$c_{Hl3}$, $c_{ll1}$ and $c_{Hq3}$, and to
$|C_i/\Lambda^2|\lesssim 0.06$--$0.2\TeV^{-2}$ for $c_{Hq1}$, $c_{Hu}$ and
$c_{Hd}$. The linear and the linear-plus-quadratic intervals agree: the
quadratic terms move the interval edges by at most 4\% of the
interval width. In the range allowed by the data, the EWPO are
therefore in the linear regime. This is different from the polarized
$WZ$ rates at the benchmark value, where the quadratic terms are of the
same size as the linear ones (Figure~\ref{fig:lin_quad}).

\begin{table}[htbp]
\centering
\begin{tabular}{lcccc}
\hline
Operator & linear & linear + quad. & $\sqrt{\Delta\chi^2}(c_i=1)$ & $\max|R_i-1|$ \\
\hline
$c_{HWB}$ & $[-0.009,\,+0.015]$ & $[-0.009,\,+0.015]$ & 167 & $0.2\%$ \\
$c_{HDD}$ & $[-0.011,\,+0.016]$ & $[-0.011,\,+0.016]$ & 155 & $<0.1\%$ \\
$c_{Hl3}$ & $[-0.017,\,+0.007]$ & $[-0.017,\,+0.007]$ & 167 & $0.4\%$ \\
$c_{ll1}$ & $[-0.023,\,+0.039]$ & $[-0.023,\,+0.039]$ & 63 & $0.5\%$ \\
$c_{Hq3}$ & $[-0.005,\,+0.020]$ & $[-0.005,\,+0.020]$ & 161 & $2.6\%$ \\
$c_{Hq1}$ & $[-0.013,\,+0.056]$ & $[-0.013,\,+0.056]$ & 60 & $0.3\%$ \\
$c_{Hu}$ & $[-0.035,\,+0.120]$ & $[-0.035,\,+0.119]$ & 27 & -- \\
$c_{Hd}$ & $[-0.204,\,+0.008]$ & $[-0.196,\,+0.008]$ & 17 & -- \\
\hline
$c_W$, $c_{\widetilde W}$, $c_{HW}$, $c_{H\Box}$ & \multicolumn{4}{c}{no contribution to the $Z$-pole observables at LO} \\
\hline
\end{tabular}
\caption{
Intervals at 95\% CL on $C_i/\Lambda^2$ in $\mathrm{TeV}^{-2}$ from the
$Z$-pole observables at LO, varying one operator at a time, with linear
and with linear-plus-quadratic predictions. The fourth column gives the
significance with which the benchmark value $C_i/\Lambda^2=1\TeV^{-2}$ is
excluded (linear plus quadratic). The last column gives the largest
change of any of the four polarized $WZ$ rates inside the
linear-plus-quadratic interval, for an EFT insertion in the production
subprocess.
}
\label{tab:ewpo_limits}
\end{table}

\begin{figure}[htbp]
\centering
\includegraphics[width=0.95\textwidth]
{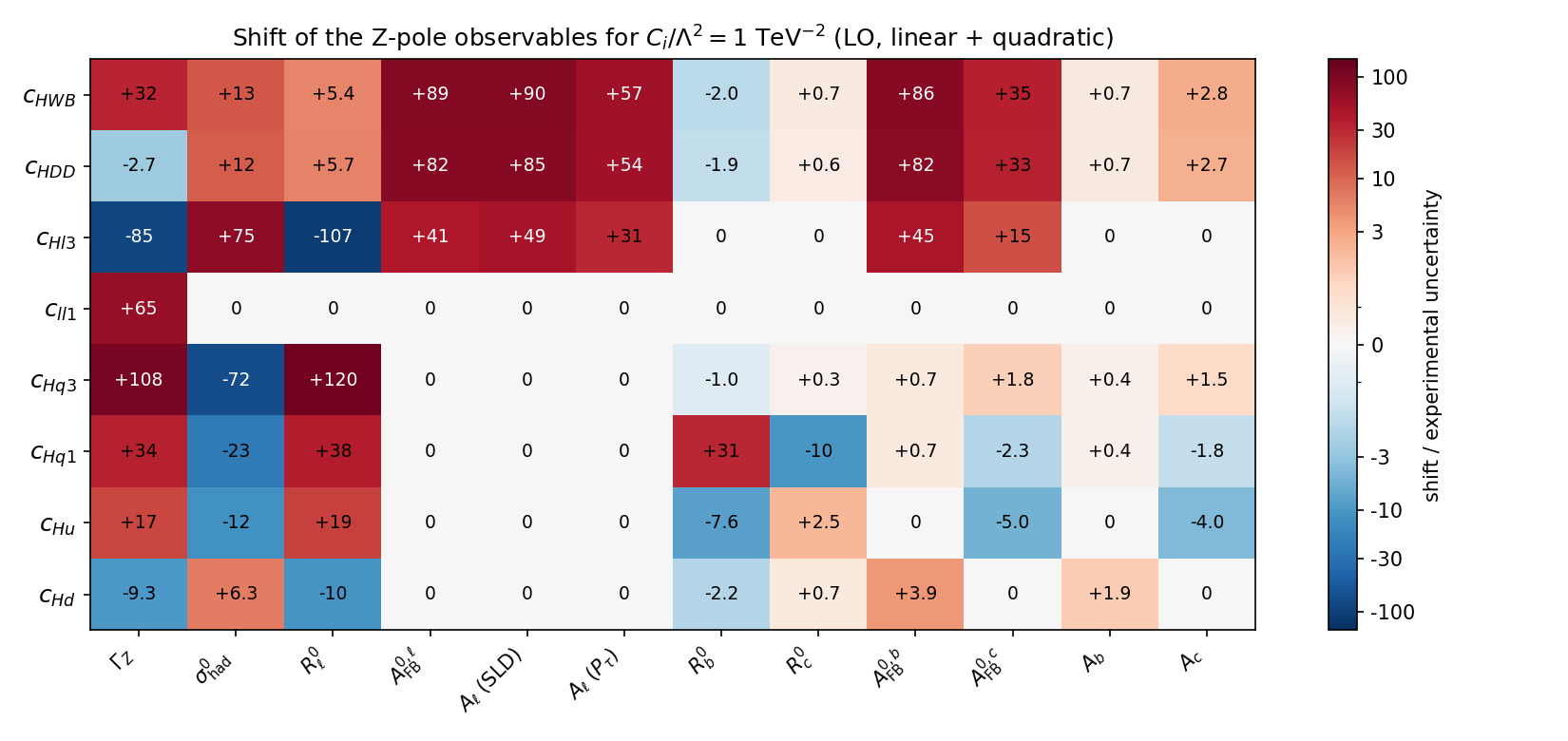}
\caption{
Shift of each $Z$-pole observable for $C_i/\Lambda^2=1\TeV^{-2}$, in units
of its experimental uncertainty, at LO with linear and quadratic terms.
}
\label{fig:ewpo_pulls}
\end{figure}

\paragraph{The benchmark points.}
The benchmark value $C_i/\Lambda^2=1\TeV^{-2}$ lies far outside these
intervals. It is excluded at between 17 and 167 standard
deviations, depending on the operator. Figure~\ref{fig:ewpo_pulls} shows
which observables are responsible. The operators $c_{HWB}$ and
$c_{HDD}$ act mainly through the effective mixing angle and shift
$A_\ell$ by up to 90 experimental standard deviations. The operators
$c_{Hl3}$ and $c_{Hq3}$ change $\Gamma_Z$ and $R^0_\ell$ by about 100
standard deviations. The four-lepton operator $c_{ll1}$ enters only
through $\GF$ and therefore changes only $\Gamma_Z$, since it cancels in
the ratios and in the asymmetries.

For the insertion at the $Z\to\ell\ell$ vertex discussed in
Section~\ref{sec:prod_vs_decay}, the relevant quantity is the change of
$A_\ell$. Inside the intervals of Table~\ref{tab:ewpo_limits} it is at
most $0.003$ for $c_{HWB}$, $c_{HDD}$ and $c_{Hl3}$, about
60 times smaller than at the benchmark value. For the insertion
in the production subprocess, the last column of
Table~\ref{tab:ewpo_limits} gives the largest change of a polarized
$WZ$ rate that is compatible with the $Z$-pole data. It is
$2.6\%$ for $c_{Hq3}$, reached in the $W_LZ_L$ configuration, and
at most $0.5\%$ for the other operators. The triple-gauge operators $c_W$ and $c_{\widetilde W}$ are not
constrained by the $Z$-pole observables at tree level. For $c_W$ a weak
constraint arises through the running of the coefficients, as discussed
in Appendix~\ref{app:rge}.

\paragraph{Flat directions.}
If all eight coefficients are free, two combinations
are not constrained by the $Z$-pole observables,
\begin{equation}
\left(c_{Hl3},\,c_{Hq3},\,c_{HWB}\right)\propto\left(1,\,1,\,-t_{\mathrm{w}}\right),
\qquad
\left(c_{ll1},\,c_{HDD},\,c_{HWB}\right)\propto\left(1,\,2,\,-1/t_{\mathrm{w}}\right),
\label{eq:flat_directions}
\end{equation}
with $t_{\mathrm{w}}=\sw/\cw=0.536$. Along both directions all the
couplings of Eq.~\eqref{eq:zcouplings} are unchanged, so the directions
remain flat when the quadratic terms are included. The second one is
specific to the $\{\GF, M_Z, M_W\}$ input scheme with $Z$-pole data only,
and is lifted once the measured electromagnetic coupling
$\alpha(M_Z)$ is added as an observable. The first one is the
reparameterization invariance of $2\to2$ fermion
scattering~\cite{Brivio:2017bnu} and is not lifted by any pole
observable. It involves $c_{Hq3}$, which changes the $W_LZ_L$ rate
strongly when inserted in the production subprocess
(Section~\ref{sec:prod_vs_decay}). Diboson production is therefore
needed to constrain it~\cite{Grojean:2018dqj,Ellis:2020unq,Ethier:2021bye},
and the polarization-resolved rates are directly sensitive to this
direction. In the eight-operator fit only $c_{Hq1}$, $c_{Hu}$ and
$c_{Hd}$ remain bounded, with 95\% CL intervals of
$[-0.08,\,+0.07]$, $[-0.17,\,+0.38]$ and
$[-0.89,\,-0.18]\TeV^{-2}$ (linear plus quadratic). The
interval for $c_{Hd}$ does not include zero because of the measured
$A^{0,b}_{\mathrm{FB}}$, which lies 2.3 standard deviations below the SM
prediction. The one-loop running of the coefficients from $1\TeV$ to
$M_Z$ lifts both flat directions; this is discussed in
Appendix~\ref{app:rge}.

\paragraph{Limitations.}
The EFT corrections to the $Z$-pole observables are evaluated at tree
level. In Appendix~\ref{app:rge} the coefficients are in addition
evolved at one loop, which includes the logarithmically enhanced part of
the NLO corrections. The finite
one-loop terms are known~\cite{Dawson:2019clf} and are not included.
Since $\ln(\Lambda/M_Z)=2.4$, they can be as large as the
logarithmic terms. The bounds on $c_W$, $c_{HW}$ and $c_{H\Box}$ and
those of Eq.~\eqref{eq:three_operator}, which exist only through the
running, are therefore estimates. Only $Z$-pole observables are used.
Evaluating the SM couplings with the effective leptonic mixing angle
instead of its tree-level value changes the single-operator interval
edges by less than 10\% of the interval width. The intervals for the
quark operators assume flavor-universal coefficients at $1\TeV$.

\section{Summary and conclusions}
\label{sec:conclusions}

In this work, we investigate how dimension-6 SMEFT interactions affect
polarized $WZ$ production and how the corresponding polarization
information is reflected in final-state kinematics. We consider the four
joint polarization configurations, $W_LZ_L$, $W_LZ_T$, $W_TZ_L$, and
$W_TZ_T$, and distinguish EFT contributions to the production subprocess
from those entering the leptonic decays.

The production-vertex study shows that the response of the polarization
channels depends strongly on the operator considered. In particular,
$c_{Hq3}$ enhances the longitudinal configuration at the chosen benchmark,
while the interference pattern of $c_W$ differs between the transverse
and mixed configurations. For the same increase of the total rate,
$c_{Hq3}$ raises the $W_LZ_L$ fraction and $c_W$ lowers it, so the joint
polarization fractions separate operators that the rate alone cannot;
the polarization-shape metric reaches $0.49$ for $c_{Hq3}$ and $0.15$
for $c_W$, against at most $1.7\times10^{-3}$ for the benchmarks with
the EFT interaction in the $Z$ decay. In contrast, an EFT interaction inserted only
in the $Z$ decay modifies the decay-angle distributions through the
lepton asymmetry $A_\ell$, which appears in the forward--backward
asymmetry of the leptons from a transverse $Z$ boson, but rescales the
four configurations by a common factor after any selection that treats
the two leptons alike. For an operator
that acts in production and in the decay, the effects add at
$\mathcal{O}(1/\Lambda^2)$: the polarization composition changes only
through production, while the decay adds a common normalization and a
change of the forward--backward asymmetry. Samples with
$c_{HWB}=1\TeV^{-2}$ in production and in both decays confirm this
(Section~\ref{sec:prod_vs_decay}). Joint polarization fractions
extracted from distributions that treat the two leptons alike therefore
probe the production operators alone, whereas a fit of the $Z$ helicity
asymmetry that assumes the SM value of $A_\ell$ would absorb a decay
effect. Since the $Z$-pole data fix the $Z$--lepton couplings far more
precisely (Section~\ref{sec:ewpo}), polarization measurements in $WZ$
are best interpreted in terms of the production Wilson coefficients,
either directly, with the parametrization of Eq.~\eqref{eq:lin_quad}
for each configuration, or through the measured fractions, with the
decay couplings taken from the $Z$-pole fit.

We also study polarization-sensitive observables constructed with
machine-learning models trained on polarized SM samples. The parton-level
study establishes that the final-state kinematics contain information
that can statistically distinguish polarization configurations. The
separate study using merged 0+1-jet samples after \textsc{Pythia8}
parton showering and detector simulation shows that this discrimination
is retained at reconstruction level. The two studies use different
sets of inputs, because the true neutrino momentum is not available at
reconstruction level and observables of the hadronic activity are added
there. Their performance can therefore not be interpreted as an
isolated measurement of shower or detector effects.

When the SM-trained model is applied to the EFT benchmarks at parton
level, the operators inserted in the production give clearly resolved
shifts of the polarization scores, dominated by $c_{Hq3}$ and $c_W$,
while the operators inserted in the $Z$ decay give shifts comparable to
the fluctuations between independent SM samples, since they leave the
production kinematics unchanged. This pattern persists after parton
showering and detector simulation: for $c_{Hq3}$ and $c_W$ the shifts
keep 63--83\% of their parton-level size and remain clearly resolved,
while $c_{HWB}$ in the $Z$ decay gives no
significant shift. Since the shifts reflect the
EFT-induced changes of the kinematics within each polarization state,
the response of the classifier has to be calibrated for each operator
before they can be translated into changes of the polarization
fractions. A quantitative assessment further requires NLO QCD
predictions for all operators. For polarized signals in the SMEFT, these
are so far available only for the bosonic
operators~\cite{Haisch:2025jqr}.

The benchmark value $C_i/\Lambda^2=1\TeV^{-2}$ is far outside the range
allowed by the $Z$-pole precision observables. At LO, with linear and
quadratic terms, these observables restrict each of the eight operators
that modify the $Z$--fermion couplings to
$|C_i/\Lambda^2|\lesssim 0.01$--$0.2\TeV^{-2}$ when one operator is
varied at a time, and the quadratic terms are negligible in this range.
Including the one-loop running of the coefficients from $1\TeV$ changes
these intervals moderately. At tree level the $Z$-pole observables do
not constrain $c_W$, and they leave two combinations of the other
operators unconstrained, one of which involves $c_{Hq3}$. The running
generates only weak constraints on these, of $1$--$2\TeV^{-2}$ on $c_W$
and of $0.5$--$0.8\TeV^{-2}$ on $c_{Hq3}$ along the unconstrained
combination. Polarized $WZ$ production is sensitive to both, and, as
shown above, its polarization composition separates them.

In summary, the polarization composition of $WZ$ production is changed
only by operators in the production subprocess, and the final-state
kinematics retain the information needed to access it experimentally.
Polarization measurements in $WZ$ are therefore most useful as probes of
the production operators that the $Z$-pole data leave weakly
constrained, $c_W$ and $c_{Hq3}$ along the flat direction of
Eq.~\eqref{eq:flat_directions}.

\section*{Acknowledgements}
We thank Ilaria Brivio for valuable comments on the manuscript.
The authors acknowledge support from the COMETA EU COST Action (CA22130).
Some of the authors acknowledge the hospitality of the
\'Ecole de Physique des Houches where this project was initiated.
This research used resources of the National Energy Research
Scientific Computing Center, a DOE Office of Science User Facility
supported by the Office of Science of the U.S. Department of Energy
under Contract No. DE-AC02-05CH11231 using NERSC award
HEP-ERCAP0037461.
GP is supported by the EU Horizon Europe research and innovation programme under the Marie-Sk\l{}odowska Curie Action (MSCA) POEBLITA, grant agreement Nr.~101149251 (CUP H45E2300129000).
RP acknowledges that this research was funded in part by NCN 2024/55/D/ST2/00934.
This work has been supported by the Deutsche Forschungsgemeinschaft
(Germany) under Germany’s Excellence Strategy-EXC 2121 “Quantum Universe”-390833306 and -
EXC 3107 533766364 “Color meets Flavor”, by the CRC-TRR 257 “Particle Physics Phenomenology after the Higgs Discovery”, Project number 396021762, and under Open Access Publication Funding-491245950.

\clearpage
\appendix

\section{Validation of different event generators}
\label{app:generator_validation}
The analysis presented in the main text relies on the generation of
polarized $WZ$ samples in the SM and SMEFT. This appendix summarizes the
validation of the event-generation setup and the comparison of the
different approaches considered for producing polarized samples.

\subsection{Validation in the SM and for \texorpdfstring{$c_W$}{cW}}
\label{app:sec_validation}
We have validated the polarized-event samples in the SM and in the SMEFT using different Monte Carlo tools (\madg~\cite{Alwall:2014hca}, \pwhg~\cite{Alioli:2010xd}, \sher~\cite{Sherpa:2024mfk}, \whiz~\cite{Kilian:2007gr}) at LO accuracy, with $c_W=1 \TeV^{-2}$.
We consider an inclusive setup for the $\Pe^+\nu_{\Pe}\mu^+\mu^-$ decay channel at the LHC@13TeV, featuring only a mass constraint on the same-flavor, opposite-sign leptons:
    \beq
    66\GeV<M_{\mu^+\mu^-}<116\GeV .
    \eeq
    The resulting cross sections are listed in Table~\ref{tab:LOcomp}.
    \begin{table}[ht]
  \begin{center}
\hspace*{-0.4cm}    \begin{tabular}{llllll}
      \hline\rule{0ex}{2.7ex}
        code &   unpol. &   LL &   LT &   TL &   TT \\
      \hline\\[-0.4cm]
      \multicolumn{6}{c}{  LO SM} \\
      \hline\\[-0.25cm]
      \madg (BW)  & 64.140(53) & 3.887(4) & 5.982(5) & 5.441(4) & 48.780(51)\\
      \sher (NWA)    & $62.360(20)$ & $ 3.727(4)$ & $ 5.795(5)$& $ 5.2538(38)$& $ 47.576(18)$\\
      \whiz (DPA)    & $61.27(7)$& $3.657(5)$ & $5.693(6)$ & $5.147(7)$ & $46.75(6)$  \\
      \pwhg (DPA)    & $61.20(2)$ & $ 3.649(1)$ & $ 5.666(2)$& $ 5.143(2)$& $ 46.74(2)$\\
      \hline\\[-0.4cm]
      \multicolumn{6}{c}{  LO EFT$_6$, $c_W/\Lambda^2=1\TeV^{-2}$ (linear contribution)} \\
      \hline\\[-0.25cm]
      \madg (BW)     & $-1.216(14)$&$0$ &$-0.576(85)$ & $-0.679(9)$ & $0.039(68)$ \\
      \sher (NWA)    & $-1.1669(29)$ & $0$ & $-0.55338(40)$ & $-0.6265(5)$ & $0.0411(23)$  \\
      \whiz (DPA)    & $-1.136(6)$ & $0$ & $-0.5447(9)$& $-0.6424(14)$&  $0.038(4)$ \\
      \pwhg (DPA)    & $-1.146(3)$ & $ 0$ & $-0.5447(5) $ & $-0.6431(6) $ & $0.040(2)$ \\
      \hline\\[-0.4cm]
      \multicolumn{6}{c}{  LO EFT$_6$, $c_W^2/\Lambda^4=1\TeV^{-4}$ (quadratic contribution)} \\
      \hline\\[-0.25cm]
      \madg (BW)     & $10.4461(9)$ & $0$& $0.1668(91)$ &$0.2146(12)$ &$10.0646(95)$ \\
      \sher (NWA)    & $12.2046(28)$ & $0$ & $0.16646(11)$ & $0.21078(14)$ & $11.8244(28)$  \\
      \whiz (DPA)    & $12.050(8)$ & $0$ & $0.16378(15)$ & $0.21134(17)$ &  $11.690(8)$ \\
      \pwhg (DPA)    & $12.047(5)$ & $0$ & $0.16360(6)$ & $0.21131(7)$ & $11.683(9)$ \\
      \hline
    \end{tabular}\qquad
  \end{center}
  \caption{Inclusive cross sections (fb) for unpolarized and doubly polarized $\PW^+(\Pe^+\nu_{\Pe})\PZ(\mu^+\mu^-)$ production and decay at the LHC@13TeV for an inclusive setup ($66\GeV<M_{\mu^+\mu^-}<116\GeV$). EW input parameters as in \citere{Pelliccioli:2025com} and the operator definition follows the SMEFTsim conventions \cite{Brivio:2017btx,Brivio:2020onw}.}\label{tab:LOcomp}
\end{table}

Sherpa simulations are based on the SMEFTsim v. 3.0.2 UFO~\cite{Degrande:2011ua,Darme:2023jdn} model using the topU3l flavor option and the MwScheme for EW inputs.

Overall, good agreement is observed among the different Monte Carlo generators for both the Standard Model and SMEFT predictions. The remaining differences are consistent with the expected variations arising from the different approximations employed by the generators, such as the Breit–Wigner, narrow-width and double-pole approximations. This comparison provides confidence in the polarized event generation used throughout the remainder of this study.

\subsection{NLO QCD corrections to the inclusive SMEFT cross sections}
\label{sec:smeft_nlo}

The results of the main text and of Table~\ref{tab:LOcomp} are obtained
at LO. To determine the size of the QCD corrections to the SMEFT
contributions, we compute the inclusive cross
section for $pp\to e^+\nu_e\,\mu^+\mu^-$ at NLO in QCD with the
SMEFT@NLO model~\cite{Degrande:2020evl} in
\textsc{MadGraph5\_aMC@NLO}~\cite{Alwall:2014hca}. This program does
not allow the selection of polarized bosons at NLO, so this comparison
is made for the unpolarized cross section. We use the mass window of
the inclusive setup of Appendix~\ref{app:sec_validation},
$66\GeV<M_{\mu^+\mu^-}<116\GeV$, and no other cut, at
$\sqrt{s}=13\TeV$, in the five-flavor scheme, with the
NNPDF3.1 NLO~\cite{Ball:2017nwa} parton distributions at both orders and fixed scales
$\mu_R=\mu_F=\mu_{\mathrm{EFT}}=(M_W+M_Z)/2=85.8\GeV$. The
calculation includes the complete off-shell process with one EFT
insertion per amplitude, which can be in the production subprocess, in
the decays or in the non-resonant diagrams, whereas the polarized
samples of Section~\ref{sec:prod_vs_decay} have the insertion either in
the production subprocess or in one of the decays. The $W$ and $Z$
widths are kept at the values used for the SM. The Wilson coefficients
of the SMEFT@NLO model are related to those of Table~\ref{tab:dim6} by
$c_{WWW}=-c_W$, $c_{\varphi WB}=c_{HWB}$, $c_{\varphi D}=c_{HDD}$,
$c_{d\varphi}=c_{H\Box}$, $c_{\varphi W}=c_{HW}$,
$c_{\varphi q}^{(3)}=c_{Hq3}$,
$c_{\varphi q}^{(-)}=c_{Hq1}-c_{Hq3}$, $c_{\varphi u}=c_{Hu}$,
$c_{\varphi d}=c_{Hd}$, $c_{\varphi l}^{(3)}=c_{Hl3}$ and
$c_{ll}^{iiii}=c_{ll}^{ijji}=c_{ll1}$~\cite{Brivio:2020onw}, with the
same value for all generations. With these relations the LO
coefficients obtained with the two models agree for all operators.

For each operator we write the cross section as
\begin{equation}
\sigma(c_k)=\sigma^{\mathrm{SM}}\left[1+A_k\,c_k+B_k\,c_k^2\right],
\label{eq:smeft_nlo_param}
\end{equation}
with $c_k=C_k/\Lambda^2$ in units of $\mathrm{TeV}^{-2}$, and determine
$A_k$ and $B_k$ from the cross sections at $c_k=\pm1\TeV^{-2}$ and at the
SM point, at LO and at NLO. The LO values are the Born contributions
of the same runs. The $K$-factors of the linear and of the quadratic
term are
\begin{equation}
K_{\mathrm{lin}}=\frac{\left(\sigma^{\mathrm{SM}}A_k\right)^{\mathrm{NLO}}}{\left(\sigma^{\mathrm{SM}}A_k\right)^{\mathrm{LO}}},
\qquad
K_{\mathrm{quad}}=\frac{\left(\sigma^{\mathrm{SM}}B_k\right)^{\mathrm{NLO}}}{\left(\sigma^{\mathrm{SM}}B_k\right)^{\mathrm{LO}}} .
\label{eq:smeft_nlo_k}
\end{equation}

The SM cross section is $61.88\pm0.02\,\mathrm{fb}$ at LO and
$104.09\pm0.07\,\mathrm{fb}$ at NLO, where the uncertainties
are those of the numerical integration. This corresponds to
$K_{\mathrm{SM}}=1.682\pm0.001$. The scale uncertainty, from the
envelope of the nine-point variation of $\mu_R$ and $\mu_F$ by factors
of two, is $^{+3.6}_{-4.7}\%$ at LO and
$^{+5.2}_{-5.1}\%$ at NLO. The NLO correction is
much larger than the LO scale uncertainty, as is known for this
process~\cite{Ohnemus:1991gb,Frixione:1992pj}: the LO cross section is
suppressed by an approximate radiation zero~\cite{Baur:1994ia}, and the
quark--gluon channels open at NLO.

\begin{figure}[htbp]
\centering
\includegraphics[width=0.9\textwidth]
{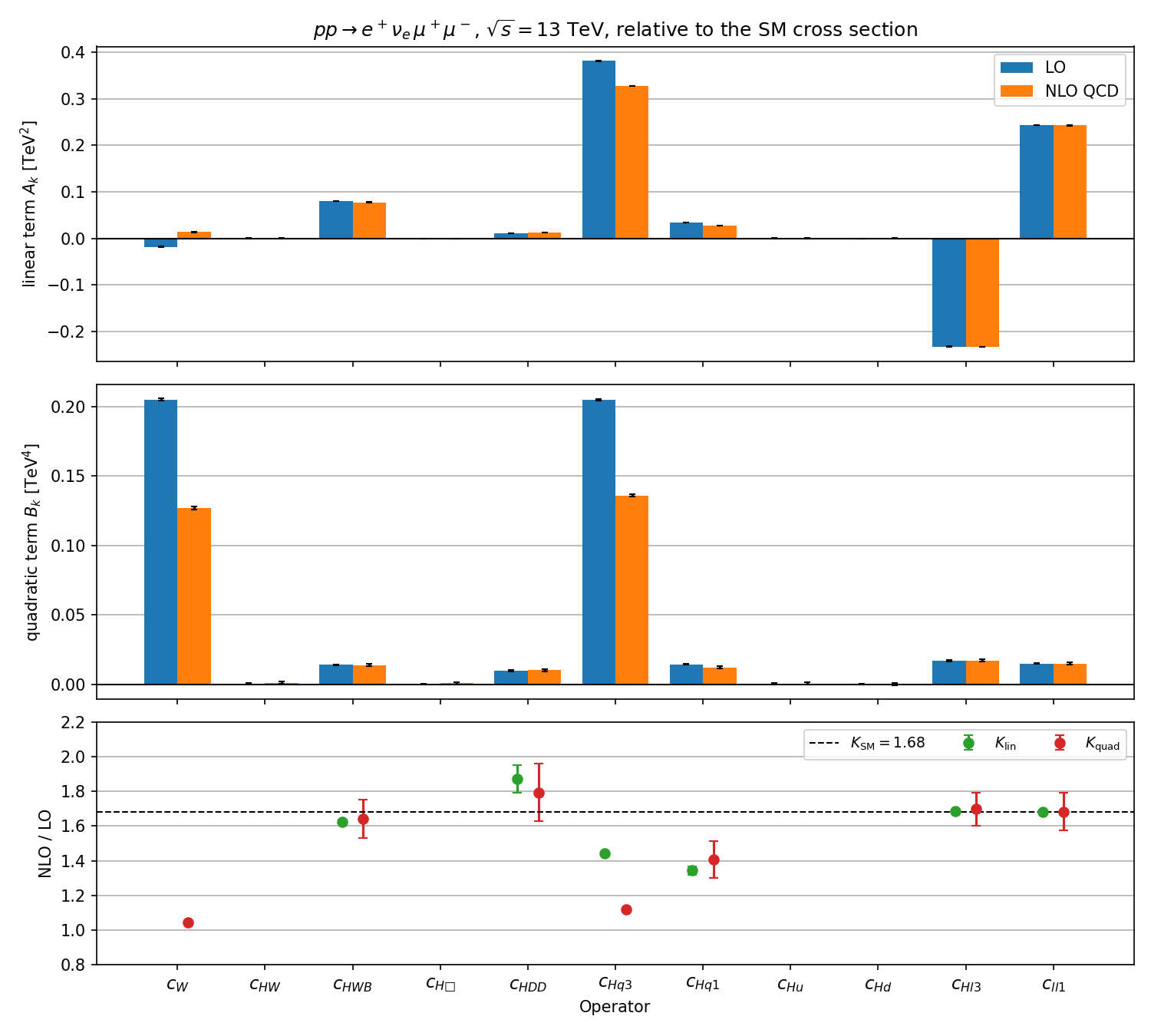}
\caption{
Linear (top) and quadratic (middle) coefficients of
Eq.~\eqref{eq:smeft_nlo_param} at LO and at NLO in QCD, and the
$K$-factors of the two terms (bottom). The dashed line is the SM
$K$-factor. The $K$-factor of the linear term of $c_W$ is negative,
$-1.215(81)$, and is not shown.
}
\label{fig:smeft_nlo}
\end{figure}

Table~\ref{tab:smeft_nlo} and Figure~\ref{fig:smeft_nlo} show the
coefficients and the $K$-factors of the SMEFT contributions. The
corrections are not described by a common $K$-factor.

The operators $c_{ll1}$ and $c_{Hl3}$ have
$K_{\mathrm{lin}}=1.6814(38)$ and $1.6884(38)$, equal to
$K_{\mathrm{SM}}$ within the uncertainties. In this process they act
through the Fermi constant and the couplings of the leptons, whereas
the QCD corrections act on the quark line. For $c_{HWB}$ and $c_{HDD}$, which
change the couplings of the $Z$ boson, $K_{\mathrm{lin}}=1.626(11)$ and
$1.873(78)$.

For the operators that modify the quark currents the corrections are
smaller than for the SM: $K_{\mathrm{lin}}=1.4444(28)$ for $c_{Hq3}$ and
$1.345(24)$ for $c_{Hq1}$, and $K_{\mathrm{quad}}=1.1180(79)$ for
$c_{Hq3}$. Relative to the SM cross section, the linear coefficient of
$c_{Hq3}$ decreases from $0.381$ at LO to $0.327$ at NLO
and the quadratic coefficient from $0.205$ to $0.136$.

For the triple-gauge operator $c_W$ the linear term changes sign,
from $A=-0.01870(65)$ at LO to $+0.01351(77)$ at NLO. For
$c_W=1\TeV^{-2}$ this is a contribution of $-1.158(40)\,\mathrm{fb}$ at
LO and of $+1.406(81)\,\mathrm{fb}$ at NLO. At LO the interference with
the SM is suppressed by the helicity selection
rule~\cite{Azatov:2016sqh}. Amplitudes with an additional parton are
not subject to this rule~\cite{Azatov:2017kzw}, which can explain that
the NLO correction to the linear term is larger in magnitude than the
LO term. The quadratic
term has $K_{\mathrm{quad}}=1.0429(94)$, so that its coefficient decreases
from $0.205$ to $0.127$. The coefficients of $c_{HW}$, $c_{H\Box}$, $c_{Hu}$ and $c_{Hd}$
are compatible with zero at both orders.

Rescaling the LO SMEFT contributions by $K_{\mathrm{SM}}$ would
therefore overestimate the linear and the quadratic term of $c_{Hq3}$ in
the inclusive cross section by 16\% and 50\%, and
would give the wrong sign for the linear term of $c_W$. These are the
two operators with the largest effect on the polarization composition
(Section~\ref{sec:prod_vs_decay}). The numbers hold for the inclusive
cross section with fixed scales; the quadratic terms of $c_W$ and
$c_{Hq3}$ receive their main contribution from large invariant masses
of the $WZ$ system, where the corrections can depend on the scale
choice and on the treatment of additional jets.

\begin{table}[htbp]
\centering
\small
\setlength{\tabcolsep}{4pt}
\begin{tabular}{lcccccc}
\hline
 & \multicolumn{3}{c}{linear} & \multicolumn{3}{c}{quadratic} \\
Operator & $A_k^{\mathrm{LO}}$ & $A_k^{\mathrm{NLO}}$ & $K_{\mathrm{lin}}$ & $B_k^{\mathrm{LO}}$ & $B_k^{\mathrm{NLO}}$ & $K_{\mathrm{quad}}$ \\
\hline
$c_W$ & $-0.01870(65)$ & $+0.01351(77)$ & $-1.215(81)$ & $+0.20504(78)$ & $+0.1271(11)$ & $1.0429(94)$ \\
$c_{HW}$ & $+0.00018(27)$ & $-0.00015(44)$ & -- & $+0.00034(45)$ & $+0.00114(83)$ & -- \\
$c_{HWB}$ & $+0.08009(22)$ & $+0.07742(46)$ & $1.626(11)$ & $+0.01404(43)$ & $+0.01370(85)$ & $1.64(11)$ \\
$c_{H\Box}$ & $-0.00054(25)$ & $-0.00044(49)$ & -- & $+0.00014(44)$ & $+0.00081(86)$ & -- \\
$c_{HDD}$ & $+0.01131(25)$ & $+0.01260(45)$ & $1.873(78)$ & $+0.00966(44)$ & $+0.01030(84)$ & $1.79(17)$ \\
$c_{Hq3}$ & $+0.38122(35)$ & $+0.32735(61)$ & $1.4444(28)$ & $+0.20473(54)$ & $+0.13607(98)$ & $1.1180(79)$ \\
$c_{Hq1}$ & $+0.03437(25)$ & $+0.02748(45)$ & $1.345(24)$ & $+0.01436(44)$ & $+0.01202(84)$ & $1.41(11)$ \\
$c_{Hu}$ & $-0.00010(26)$ & $-0.00033(52)$ & -- & $+0.00032(44)$ & $+0.00042(88)$ & -- \\
$c_{Hd}$ & $-0.00027(24)$ & $+0.00027(43)$ & -- & $+0.00017(43)$ & $+0.00027(83)$ & -- \\
$c_{Hl3}$ & $-0.23251(25)$ & $-0.23339(49)$ & $1.6884(38)$ & $+0.01695(44)$ & $+0.01711(85)$ & $1.698(94)$ \\
$c_{ll1}$ & $+0.24308(27)$ & $+0.24298(51)$ & $1.6814(38)$ & $+0.01494(44)$ & $+0.01495(86)$ & $1.68(11)$ \\
\hline
\end{tabular}
\caption{
Linear and quadratic coefficients of Eq.~\eqref{eq:smeft_nlo_param} for
the inclusive $pp\to e^+\nu_e\,\mu^+\mu^-$ cross section at LO and at NLO
in QCD, in units of $\mathrm{TeV}^{2}$ and $\mathrm{TeV}^{4}$, and the
$K$-factors of Eq.~\eqref{eq:smeft_nlo_k}. The numbers in parentheses
are the integration uncertainties on the last digits. A dash means that
the LO term is compatible with zero. The SM $K$-factor is
$1.682\pm0.001$.
}
\label{tab:smeft_nlo}
\end{table}

\subsection{Comparison of MadSpin and MadSpin2}
\label{app:madspin_versions}

The decays of the polarized $W$ and $Z$ bosons can be generated with
\textsc{MadSpin}~\cite{Artoisenet:2012st}. Its new version,
\textsc{MadSpin2}~\cite{Argyropoulos:2026qnd}, obtains the spin correlations
from the spin-density matrices of the production and of the decay
instead of the matrix element of the complete process, and uses a
different procedure to put the decaying bosons off their mass shell.
We compare the two versions for the four joint polarization states,
with $100{,}000$ events per sample, at the level of the LHE files.
The samples are SM $pp\to W^+Z$ events at LO and $\sqrt{s}=13.6\TeV$, generated with \textsc{MadGraph5\_aMC@NLO}~3.8.0 and decayed to $e^+\nu_e\,\mu^+\mu^-$ with the options \texttt{spinmode madspin\_v1} (MadSpin) and \texttt{spinmode madspin} (MadSpin2).
Both sets decay the same production events. Quantities that are fixed
by the production kinematics, such as $M(WZ)$, are therefore identical
in the two sets and are not compared, and for observables that depend
mainly on the production kinematics the $\chi^2$ underestimates the
significance of a difference.
For each observable and each state we compute the $\chi^2$ between the
two normalized distributions, using their statistical uncertainties.

\begin{figure}[htbp]
\centering
\includegraphics[width=0.49\textwidth]{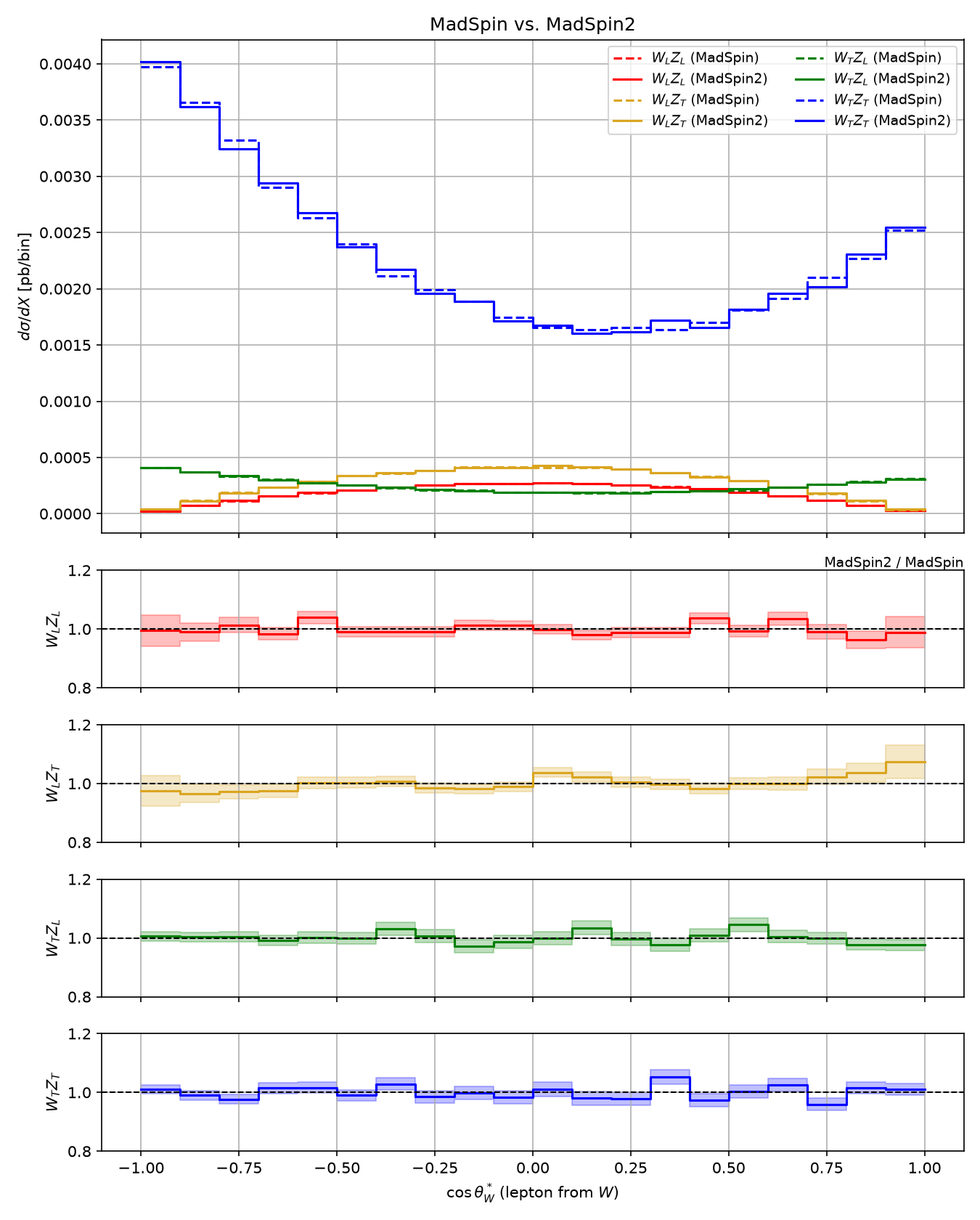}
\includegraphics[width=0.49\textwidth]{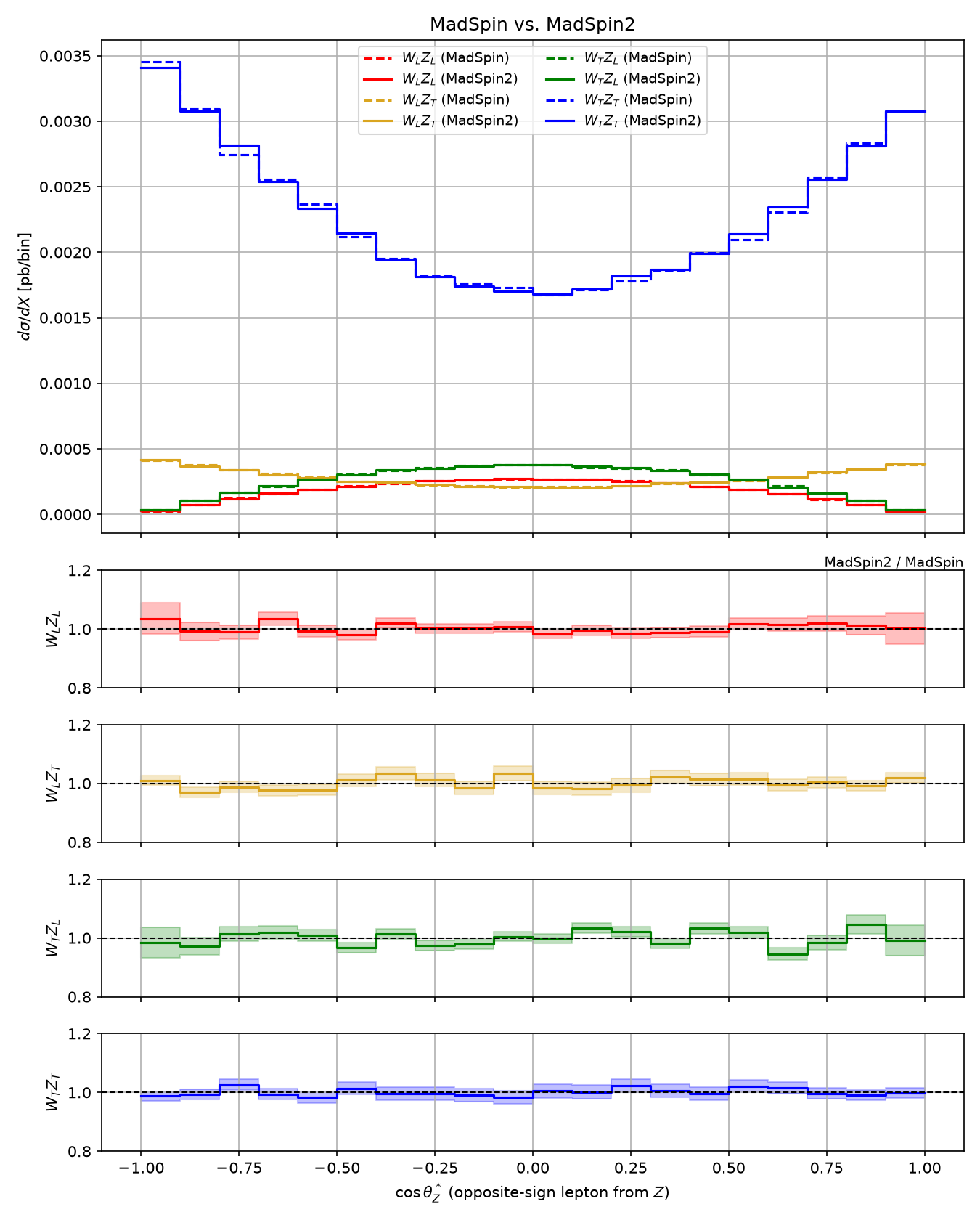}\\
\includegraphics[width=0.49\textwidth]{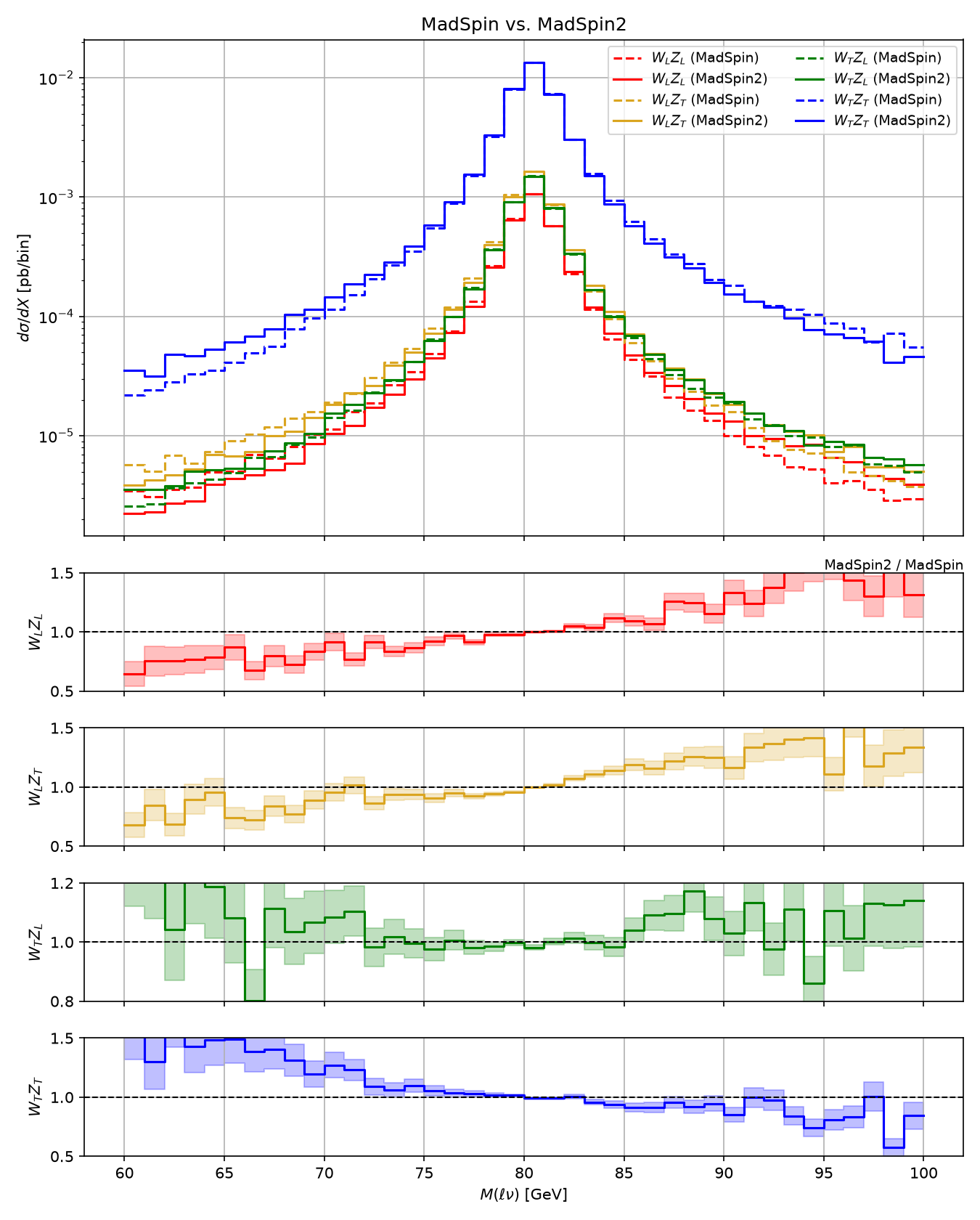}
\includegraphics[width=0.49\textwidth]{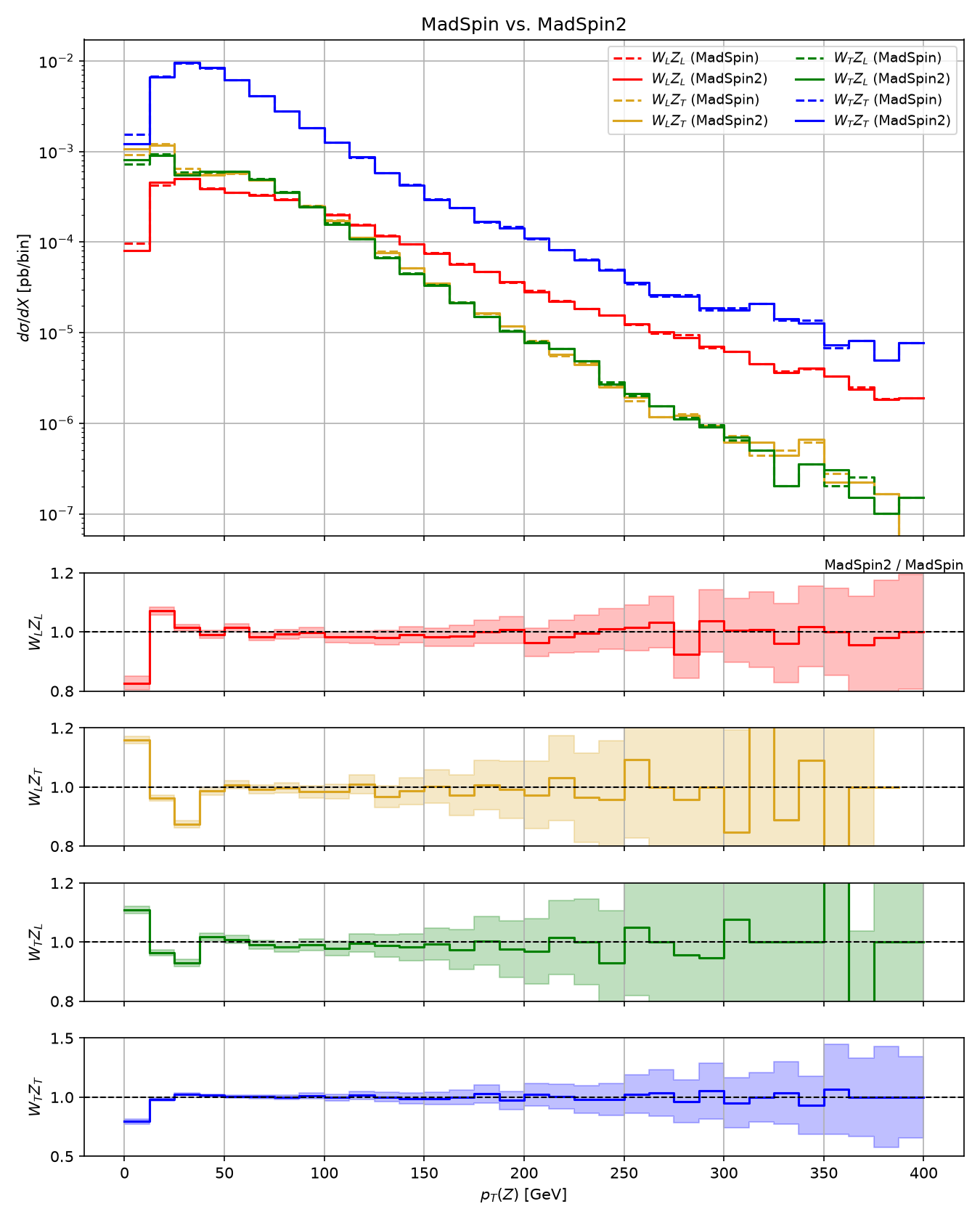}
\caption{
Distributions of $\cos\theta^*_W$, $\cos\theta^*_Z$, $M(\ell\nu)$ and
$p_T(Z)$ for the four joint polarization states obtained with MadSpin
(dashed) and MadSpin2 (solid). The lower panels show the ratio of
MadSpin2 to MadSpin with its statistical uncertainty, computed as for independent samples.
}
\label{fig:madspin_versions}
\end{figure}

The ratio of the cross sections after the decays, MadSpin2 to
MadSpin, is between 1.0003 and 1.0005 for the four states. It is
fixed by the branching fractions used by the two versions and is not a
test of the decay kinematics. The decay angles $\theta^*_W$ and $\theta^*_Z$ of the
charged leptons in the rest frames of their parent bosons, which carry
the polarization information, have a $\chi^2$ per degree of freedom
between 0.40 and 1.59. We compare 21 distributions for each
state. Of these 84 comparisons, 18 have a $p$-value below
0.01, where about 1 would be expected for statistically
compatible samples. The distributions that differ at this level are $M(\ell^+\ell^-)$, $p_T(Z)$, $M(\ell\nu)$, $\Delta\phi(\ell^+,\ell^-)$, $\Delta R(\ell^+,\ell^-)$, the leading $p_T(\ell_Z)$, with $\chi^2$ per degree of freedom of up to 12.4, 10.5, 7.3, 3.1, 2.5, 2.0, respectively.
Table~\ref{tab:madspin_versions} lists the results for the main
observables, and Figure~\ref{fig:madspin_versions} shows four of them.

The differences are in the line shapes of the two bosons and at low
transverse momentum of the bosons. For $W_LZ_L$, $W_LZ_T$, $W_TZ_L$ and $W_TZ_T$ the mean of
$M(\ell\nu)$ changes by $+0.38$, $+0.33$, $+0.02$ and $-0.25\GeV$ and that of
$M(\ell^+\ell^-)$ by $+0.65$, $+0.21$, $+0.46$ and $-0.34\GeV$, with
statistical uncertainties of about $0.02\GeV$. The lower part of
Table~\ref{tab:madspin_versions} gives the ratio of MadSpin2 to MadSpin for
the fraction of events in the tails of the two line shapes and at low
$p_T(Z)$. These fractions change by up to 33\% for the
tails and by up to 21\% for $p_T(Z)<12.5\GeV$.
The line shape of the $W$ boson is shifted to larger masses in $W_LZ_L$ and $W_LZ_T$ and to smaller masses in $W_TZ_T$.
For the $W$ boson in $W_TZ_L$ both tails are enhanced and the mean is not shifted.
The line shape of the $Z$ boson is shifted to larger masses in $W_LZ_L$, $W_LZ_T$ and $W_TZ_L$ and to smaller masses in $W_TZ_T$.
The separation of the two leptons from the $Z$ decay ($\Delta R(\ell^+,\ell^-)$ and $\Delta\phi(\ell^+,\ell^-)$), which depends on
$M(\ell^+\ell^-)$ and $p_T(Z)$, differs as well.
The decay angles, from which the polarization is extracted, are
compatible between the two versions at the statistical precision of
this comparison.

\begin{table}[htbp]
\centering
\begin{tabular}{lcccc}
\hline
Observable & $W_LZ_L$ & $W_LZ_T$ & $W_TZ_L$ & $W_TZ_T$ \\
\hline
$\sigma$ ratio & 1.0005 & 1.0004 & 1.0003 & 1.0003 \\
\hline
$\cos\theta^*_W$ & 17.8/19 & 18.8/19 & 15.5/19 & 21.5/19 \\
$\cos\theta^*_Z$ & 10.6/19 & 17.2/19 & 30.2/19 & 7.6/19 \\
$M(\ell\nu)$ & 284.4/39 & 280.9/39 & 48.7/39 & 162.8/39 \\
$M(\ell^+\ell^-)$ & 481.8/39 & 163.7/39 & 312.2/39 & 217.5/39 \\
$p_T(Z)$ & 81.8/31 & 315.6/30 & 130.2/31 & 92.0/31 \\
$p_T(\ell_W)$ & 40.4/29 & 36.3/27 & 36.9/28 & 16.4/29 \\
leading $p_T(\ell_Z)$ & 18.0/29 & 56.6/29 & 43.9/29 & 48.9/29 \\
$E_T^{\mathrm{miss}}$ & 19.8/29 & 47.5/29 & 26.9/29 & 38.3/29 \\
$\Delta R(\ell_W,\ell_Z)$ & 27.6/29 & 18.9/29 & 15.0/29 & 48.0/29 \\
$\Delta\phi(\ell^+,\ell^-)$ & 51.7/35 & 110.0/35 & 69.3/35 & 65.5/35 \\
\hline
\multicolumn{5}{l}{Ratio of event fractions} \\
\hline
$M(\ell\nu)<75\GeV$ & $0.80\pm0.02$ & $0.86\pm0.02$ & $1.06\pm0.02$ & $1.22\pm0.03$ \\
$M(\ell\nu)>85\GeV$ & $1.25\pm0.02$ & $1.26\pm0.02$ & $1.08\pm0.02$ & $0.89\pm0.01$ \\
$M(\ell^+\ell^-)<86\GeV$ & $0.74\pm0.01$ & $0.98\pm0.02$ & $0.86\pm0.01$ & $1.22\pm0.02$ \\
$M(\ell^+\ell^-)>96\GeV$ & $1.33\pm0.02$ & $1.14\pm0.02$ & $1.29\pm0.02$ & $0.88\pm0.01$ \\
$p_T(Z)<12.5\GeV$ & $0.83\pm0.02$ & $1.16\pm0.01$ & $1.11\pm0.01$ & $0.79\pm0.01$ \\
\hline
\end{tabular}
\caption{
Comparison of MadSpin and MadSpin2 for the four joint polarization
states. First line: ratio of the cross sections after the decays.
Middle part: $\chi^2$ per number of degrees of freedom between the
normalized distributions. Lower part: ratio of MadSpin2 to MadSpin for
the fraction of events in the given region, with its statistical
uncertainty, which takes into account that the two sets share the production events.
}
\label{tab:madspin_versions}
\end{table}

\section{Kinematic observables}
\label{app:observables}

Table~\ref{tab:observables} lists the kinematic and angular observables
of Section~\ref{sec:observables}.
The scattering angle $|\cos\theta_W|$ is constructed following
Ref.~\cite{ATLAS:2024qbd}. The $W$-boson four-momentum is boosted from
the laboratory frame to the diboson center-of-mass frame, giving
$p'_W$, with spatial momentum $\vec{p}\,'_W$. The scattering angle is
then defined as
\begin{equation}
|\cos\theta_W|
=
\frac{
|\vec{p}\,'_W\cdot\hat{z}|
}{
|\vec{p}\,'_W|
},
\qquad
\hat{z}=(0,0,1).
\end{equation}

\begin{table}[htbp]
  \centering
  \renewcommand{\arraystretch}{1.25}
  \begin{tabular}{ccc}
    \hline
    Masses and transverse momenta & Rapidities and separations & Decay and scattering angles \\
    \hline
    {\color{blue}$M_{4\ell}$ [GeV]}               & $y_{e^+}$                              & {\color{blue}$\cos\theta^{*}_{e^+}$} \\
    {\color{red}$M^{\mathrm{rec}}_{4\ell}$ [GeV]} & $y_{\mu^+\mu^-}$                       & {\color{red}$\cos\theta^{*\,\mathrm{rec}}_{e^+}$} \\
    $M_{e^+\mu^+}$ [GeV]                          & $|\Delta y_{\mu^+,\mu^-}|$             & {\color{blue}$\cos\theta^{*}_{\mu^+}$} \\
    $M_{\mu^+\mu^-}$ [GeV]                        & $|\Delta y_{e^+,\mu^+}|$               & {\color{red}$\cos\theta^{*\,\mathrm{rec}}_{\mu^+}$} \\
    $p_{\mathrm{T},4\ell}$ [GeV]                  & $|\Delta y_{e^+,(\mu^+\mu^-)}|$        & {\color{blue}$|\cos\theta_W|$} \\
    $p_{\mathrm{T},e^+\mu^+}$ [GeV]               & $\Delta\phi_{\mu^+,\mu^-}$ [$^{\circ}$] & {\color{red}$|\cos\theta^{\mathrm{rec}}_W|$} \\
    $p_{\mathrm{T},\mu^+\mu^-}$ [GeV]             & $\Delta\phi_{e^+,\mu^+}$ [$^{\circ}$]   & $\cos\Delta\theta_{\mu^+,\mu^-}$ \\
    $p_{\mathrm{T},\nu_e}$ [GeV]                  & $\Delta R_{\mu^+,\mu^-}$               & $\cos\Delta\theta_{e^+,\mu^+}$ \\
    $p_{\mathrm{T},e^+}$ [GeV]                    & $\Delta R_{e^+,\mu^+}$                 & \\
    $p_{\mathrm{T},\mu^-}$ [GeV]                  &                                        & \\
    \hline
  \end{tabular}
  \caption{Kinematic and angular observables considered in the analysis,
    for the channel of Eq.~\eqref{eq:processdef}. Observables shown in red
    use the reconstructed longitudinal neutrino momentum of
    Section~\ref{sec:observables}, while those shown in blue use the
    MC-truth neutrino momentum.}
  \label{tab:observables}
\end{table}

\section{LO coefficients of the $Z$-pole observables}
\label{app:ewpo_coefficients}

Tables~\ref{tab:ewpo_linear} and~\ref{tab:ewpo_quadratic} list the
tree-level SM values and the coefficients of Eq.~\eqref{eq:ewpo_param}
in the $\{\GF, M_Z, M_W\}$ input scheme, for $C_i/\Lambda^2$ in
$\mathrm{TeV}^{-2}$, with $\GF=1.1663787\times10^{-5}\GeV^{-2}$,
$M_Z=91.1876\GeV$ and $M_W=80.387\GeV$. The tree-level SM values are
given for reference only; the fit uses the SM predictions of
Ref.~\cite{ParticleDataGroup:2022pth}.

\begin{table}[htbp]
\centering
\footnotesize
\setlength{\tabcolsep}{3pt}
\renewcommand{\arraystretch}{1.25}
\begin{tabular}{lccccccccc}
\hline
Observable & SM (LO) & $c_{HWB}$ & $c_{HDD}$ & $c_{Hl3}$ & $c_{ll1}$ & $c_{Hq3}$ & $c_{Hq1}$ & $c_{Hu}$ & $c_{Hd}$ \\
\hline
$\Gamma_Z$ [GeV] & 2.4442 & $+0.0679$ & $-0.0107$ & $-0.2026$ & $+0.1482$ & $+0.2389$ & $+0.0693$ & $+0.0359$ & $-0.0269$ \\
$\sigma^0_{\mathrm{had}}$ [nb] & 42.0278 & $+0.1235$ & $+0.1154$ & $+2.3580$ & 0 & $-2.2918$ & $-0.6647$ & $-0.3439$ & $+0.2580$ \\
$R^0_\ell$ & 20.1956 & $+0.3070$ & $+0.2866$ & $-2.6829$ & 0 & $+2.8473$ & $+0.8258$ & $+0.4273$ & $-0.3205$ \\
$A^{0,\ell}_{\mathrm{FB}}$ & 0.03454 & $+0.0627$ & $+0.0586$ & $+0.0336$ & 0 & 0 & 0 & 0 & 0 \\
$A_\ell$ & 0.21460 & $+0.1948$ & $+0.1819$ & $+0.1043$ & 0 & 0 & 0 & 0 & 0 \\
$R^0_b$ & 0.21934 & $-0.0011$ & $-0.0011$ & 0 & 0 & $-0.000612$ & $+0.0213$ & $-0.0046$ & $-0.0018$ \\
$R^0_c$ & 0.17098 & $+0.0017$ & $+0.0016$ & 0 & 0 & $+0.000917$ & $-0.0320$ & $+0.0070$ & $+0.0027$ \\
$A^{0,b}_{\mathrm{FB}}$ & 0.15144 & $+0.1399$ & $+0.1307$ & $+0.0736$ & 0 & $+0.0013$ & $+0.0013$ & 0 & $+0.0075$ \\
$A^{0,c}_{\mathrm{FB}}$ & 0.11214 & $+0.1152$ & $+0.1075$ & $+0.0545$ & 0 & $+0.0071$ & $-0.0071$ & $-0.0169$ & 0 \\
$A_b$ & 0.94090 & $+0.0153$ & $+0.0142$ & 0 & 0 & $+0.0082$ & $+0.0082$ & 0 & $+0.0468$ \\
$A_c$ & 0.69674 & $+0.0829$ & $+0.0774$ & 0 & 0 & $+0.0444$ & $-0.0444$ & $-0.1050$ & 0 \\
\hline
\end{tabular}
\caption{Tree-level SM values and linear coefficients $a_i$ of
Eq.~\eqref{eq:ewpo_param}.}
\label{tab:ewpo_linear}
\end{table}

\begin{table}[htbp]
\centering
\footnotesize
\setlength{\tabcolsep}{3pt}
\renewcommand{\arraystretch}{1.25}
\begin{tabular}{lcccccccc}
\hline
Observable & $c_{HWB}$ & $c_{HDD}$ & $c_{Hl3}$ & $c_{ll1}$ & $c_{Hq3}$ & $c_{Hq1}$ & $c_{Hu}$ & $c_{Hd}$ \\
\hline
$\Gamma_Z$ [GeV] & $+0.0056$ & $+0.0045$ & $+0.0070$ & $+0.0022$ & $+0.0091$ & $+0.0091$ & $+0.0037$ & $+0.0055$ \\
$\sigma^0_{\mathrm{had}}$ [nb] & $+0.3004$ & $+0.2636$ & $+0.0797$ & 0 & $-0.0413$ & $-0.0838$ & $-0.0340$ & $-0.0520$ \\
$R^0_\ell$ & $-0.1730$ & $-0.1465$ & $+0.0470$ & 0 & $+0.1090$ & $+0.1090$ & $+0.0436$ & $+0.0654$ \\
$A^{0,\ell}_{\mathrm{FB}}$ & $+0.0264$ & $+0.0239$ & $+0.0076$ & 0 & 0 & 0 & 0 & 0 \\
$A_\ell$ & $-0.0064$ & $-0.0028$ & $-0.0018$ & 0 & 0 & 0 & 0 & 0 \\
$R^0_b$ & $-0.000193$ & $-0.000184$ & 0 & 0 & $-0.0000182$ & $-0.000977$ & $-0.000375$ & $+0.000340$ \\
$R^0_c$ & $+0.000289$ & $+0.000276$ & 0 & 0 & $+0.0000273$ & $+0.0015$ & $+0.000563$ & $-0.000511$ \\
$A^{0,b}_{\mathrm{FB}}$ & $-0.0025$ & $-0.000169$ & $-0.0013$ & 0 & $-0.000135$ & $-0.000135$ & 0 & $-0.0014$ \\
$A^{0,c}_{\mathrm{FB}}$ & $+0.0077$ & $+0.0084$ & $-0.000956$ & 0 & $-0.000737$ & $-0.000737$ & $-0.000678$ & 0 \\
$A_b$ & $-0.0012$ & $-0.000826$ & 0 & 0 & $-0.000838$ & $-0.000838$ & 0 & $-0.0084$ \\
$A_c$ & $-0.0066$ & $-0.0046$ & 0 & 0 & $-0.0046$ & $-0.0046$ & $-0.0042$ & 0 \\
\hline
\end{tabular}
\caption{Diagonal quadratic coefficients $b_{ii}$ of
Eq.~\eqref{eq:ewpo_param}.}
\label{tab:ewpo_quadratic}
\end{table}

\section{Renormalization group evolution of the $Z$-pole constraints}
\label{app:rge}

The intervals of Table~\ref{tab:ewpo_limits} treat the Wilson
coefficients as scale independent. The $Z$-pole observables probe them
at $\mu=M_Z$, whereas the natural scale to define them is the EFT scale.
We therefore define the coefficients at $\mu=\Lambda=1\TeV$ and evolve
them to $M_Z$ with the one-loop SMEFT renormalization group
equations~\cite{Jenkins:2013zja,Jenkins:2013wua,Alonso:2013hga}, solved
numerically with the \textsc{wilson} package~\cite{Aebischer:2018bkb}.
In the range of interest the evolution is linear,
\begin{equation}
c_i(M_Z)=\sum_j U_{ij}(M_Z,\Lambda)\,c_j(\Lambda),
\label{eq:rge}
\end{equation}
and the tree-level expressions of Eq.~\eqref{eq:ewpo_param} are
evaluated with $c_i(M_Z)$. The top Yukawa coupling makes the
flavor-universal coefficients at $1\TeV$ generation dependent at $M_Z$
and generates the operators $c_{Hl1}$ and $c_{He}$, so the couplings of
Eq.~\eqref{eq:zcouplings} are evaluated for each generation separately.
The largest effects on the $Z$-pole observables are
\begin{align}
c_{HDD}(M_Z)&=0.82\,c_{HDD}-0.27\,c_{Hq1}+0.22\,c_{Hu}-0.0086\,c_{H\Box}+\dots,
\nonumber\\
c_{HWB}(M_Z)&=0.90\,c_{HWB}-0.0064\,c_{W}-0.0068\,c_{HW}+\dots,
\label{eq:rge_mixing}
\end{align}
with the coefficients on the right-hand side taken at $1\TeV$. The
mixing of $c_{Hq1}$ and $c_{Hu}$ into $c_{HDD}$ is proportional to the
square of the top Yukawa coupling and comes from the third-generation
quarks. The operators $c_W$, $c_{HW}$ and $c_{H\Box}$, which do not
enter the $Z$-pole observables at tree level, contribute through their
mixing into $c_{HWB}$ and $c_{HDD}$.

\begin{figure}[htbp]
\centering
\includegraphics[width=\textwidth]
{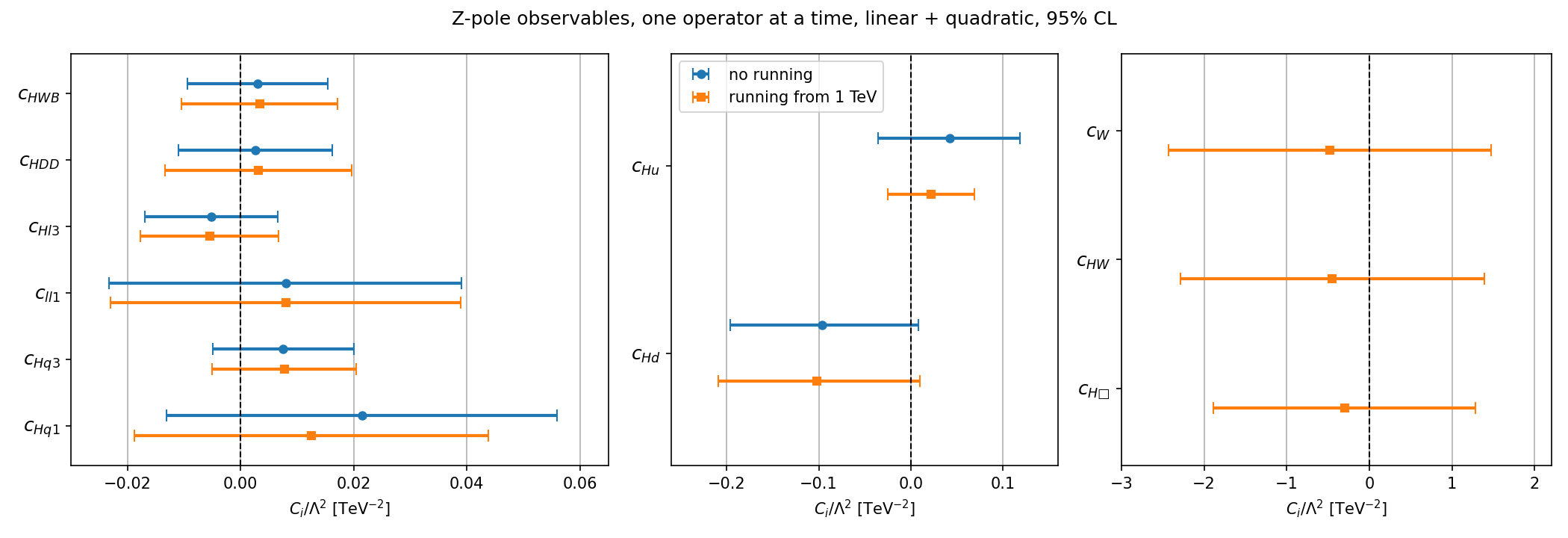}
\caption{
Best-fit values and 95\% CL intervals on $C_i/\Lambda^2$ from the
$Z$-pole observables, varying one operator at a time, with
linear-plus-quadratic predictions, without the running and with the
coefficients defined at $\mu=1\TeV$ and evolved to $M_Z$. The three
panels use different horizontal scales. The operators of the right
panel are not constrained without the running.
}
\label{fig:ewpo_rge_intervals}
\end{figure}

Table~\ref{tab:ewpo_rge} and Figure~\ref{fig:ewpo_rge_intervals} compare
the single-operator intervals without and with the running. Because of
the mixing into $c_{HDD}$, the upper edge for $c_{Hu}$ moves from
$0.119$ to $0.069\TeV^{-2}$, and the interval for
$c_{Hq1}$ changes from $[-0.013,\,+0.056]$ to $[-0.019,\,+0.044]\TeV^{-2}$. For the other operators that enter at tree level the
interval width changes by at most 22\%. The operators
$c_W$, $c_{HW}$ and $c_{H\Box}$ become constrained, at the level of
$|C_i/\Lambda^2|\lesssim 1.3$--$2.4\TeV^{-2}$. The quadratic terms remain
negligible: they move the interval edges by at most 4\% of the
interval width.

\begin{table}[htbp]
\centering
\begin{tabular}{lccc}
\hline
 & no running & \multicolumn{2}{c}{running from $1\TeV$} \\
Operator & linear + quad. & linear & linear + quad. \\
\hline
$c_{HWB}$ & $[-0.009,\,+0.015]$ & $[-0.010,\,+0.017]$ & $[-0.010,\,+0.017]$ \\
$c_{HDD}$ & $[-0.011,\,+0.016]$ & $[-0.013,\,+0.020]$ & $[-0.013,\,+0.020]$ \\
$c_{Hl3}$ & $[-0.017,\,+0.007]$ & $[-0.018,\,+0.007]$ & $[-0.018,\,+0.007]$ \\
$c_{ll1}$ & $[-0.023,\,+0.039]$ & $[-0.023,\,+0.039]$ & $[-0.023,\,+0.039]$ \\
$c_{Hq3}$ & $[-0.005,\,+0.020]$ & $[-0.005,\,+0.021]$ & $[-0.005,\,+0.020]$ \\
$c_{Hq1}$ & $[-0.013,\,+0.056]$ & $[-0.019,\,+0.044]$ & $[-0.019,\,+0.044]$ \\
$c_{Hu}$ & $[-0.035,\,+0.119]$ & $[-0.025,\,+0.069]$ & $[-0.025,\,+0.069]$ \\
$c_{Hd}$ & $[-0.196,\,+0.008]$ & $[-0.218,\,+0.010]$ & $[-0.209,\,+0.010]$ \\
\hline
$c_W$ & -- & $[-2.43,\,+1.48]$ & $[-2.43,\,+1.48]$ \\
$c_{HW}$ & -- & $[-2.29,\,+1.39]$ & $[-2.29,\,+1.39]$ \\
$c_{H\Box}$ & -- & $[-1.88,\,+1.28]$ & $[-1.88,\,+1.28]$ \\
\hline
\end{tabular}
\caption{
Intervals at 95\% CL on $C_i/\Lambda^2$ in $\mathrm{TeV}^{-2}$ from the
$Z$-pole observables, varying one operator at a time. In the last two
columns the coefficients are defined at $\mu=1\TeV$ and evolved to $M_Z$
at one loop. A dash means that the operator is not constrained.
}
\label{tab:ewpo_rge}
\end{table}

The running also lifts the two flat directions of
Eq.~\eqref{eq:flat_directions}, because a combination that leaves the
couplings unchanged at $1\TeV$ does not leave them unchanged at $M_Z$.
When $c_{Hq3}$, $c_{Hl3}$ and $c_{HWB}$ are varied together, the
$Z$-pole data give
\begin{equation}
c_{Hq3}\in[-0.52,\,+0.82],\qquad
c_{Hl3}\in[-0.53,\,+0.83],\qquad
c_{HWB}\in[-0.44,\,+0.28]\ \TeV^{-2}
\label{eq:three_operator}
\end{equation}
at 95\% CL, whereas none of the three is constrained without the
running. These intervals are 25--60 times wider than the
single-operator ones. At the two edges of the $c_{Hq3}$ interval the
$W_LZ_L$ rate changes by $-10\%$ and $+169\%$ for an
insertion in the production subprocess, to be compared with the
$2.6\%$ of Table~\ref{tab:ewpo_limits}. Along this direction the
polarized $WZ$ rates are therefore far more sensitive than the $Z$-pole
observables. When all eleven coefficients are varied together, the
$Z$-pole observables constrain, in the linear approximation,
six combinations to better than $1\TeV^{-2}$, as without the
running. The remaining five combinations are constrained only
weakly or not at all.

\clearpage

\bibliographystyle{JHEP}
\bibliography{polwzeft}
\end{document}